\documentclass[aps,prd,reprint,nofootinbib,superscriptaddress,floatfix]{revtex4-2}
\usepackage{amsmath,amssymb,bm,graphicx}
\usepackage{tikz}
\usetikzlibrary{arrows.meta,decorations.markings,decorations.pathmorphing}
\usepackage[colorlinks=true,citecolor=blue,linkcolor=blue,urlcolor=blue]{hyperref}

\hypersetup{pdftitle={Probing High-Frequency Gravitational Waves in Large Underground Experiments},pdfauthor={Hongliang Tian, Yuanlin Gong, and Lei Wu}}

\newcommand{\dd}{\mathrm{d}}
\newcommand{\hc}{h_c}
\newcommand{\ascr}{a_{\mathrm{s}}}

\begin{document}
\title{Probing High-Frequency Gravitational Waves in Large Underground Experiments}

\author{Hongliang Tian}
\email{hongliangtian@njnu.edu.cn}
\affiliation{Department of Physics and Institute of Theoretical Physics, Nanjing Normal University, Nanjing, 210023, China}

\author{Yuanlin Gong}
\email{yuanlingong@nnu.edu.cn}
\affiliation{Department of Physics and Institute of Theoretical Physics, Nanjing Normal University, Nanjing, 210023, China}

\author{Lei Wu}
\email{leiwu@njnu.edu.cn}
\affiliation{Department of Physics and Institute of Theoretical Physics, Nanjing Normal University, Nanjing, 210023, China}
\affiliation{Nanjing Key Laboratory of Particle Physics and Astrophysics, Nanjing, 210023, China}

\author{Bin Zhu}
\email{zhubin@mail.nankai.edu.cn}
\affiliation{School of Physics, Yantai University, Yantai 264005, China}


\begin{abstract}
We propose to search for High-Frequency Gravitational Waves (HFGWs) in large underground detectors via inverse graviton photoproduction, $g+X\to\gamma+X$, using the electromagnetic energy deposited by the outgoing photon $\gamma$. We calculate the tree-level cross sections $\sigma$ for atomic targets $X$, including all channels from graviton -matter and -photon couplings. Above the atomic screening scale, $t$-channel photon exchange gives rise to a $1/q^2$ enhancement of $d\sigma/dq^2$ at small momentum transfers, favoring forward scattering when the incident energy is sufficiently high. In the energy ranges probed here, the small target recoil allows the outgoing photon to carry nearly all of the incident graviton energy. Using published data from large underground experiments, such as PandaX-4T, XENONnT, LZ, Borexino, and Super-Kamiokande~IV, We derive leading laboratory limits spanning keV to MeV scale. Below $2\times10^{20}\,\mathrm{Hz}$, liquid-xenon experiments constrain the characteristic strain $h_c$ to as low as $2.00\times10^{-27}$, while the larger neutrino-detector exposures yield limits reaching $2.81\times10^{-31}$. These results extend the laboratory reach of CAST and complement astronomical bounds. Our approach opens up searches at lower energies with low-threshold detectors such as CDEX and at higher energies with neutrino telescopes such as IceCube.

\end{abstract}

\maketitle

\section{Introduction}
The first direct observation of gravitational waves (GWs) recorded a signal sweeping from 35 to 250 Hz during a binary black-hole merger~\cite{LIGOScientific:2016aoc}. Ground-based interferometers now probe a population of compact binaries~\cite{LIGOScientific:2017vwq,KAGRA:2021vkt}, while pulsar timing arrays probe a stochastic signal at nanohertz frequencies~\cite{NANOGrav:2023gor,Xu:2023wog,Reardon:2023gzh,EPTA:2023fyk,Miles:2024seg}. High-frequency gravitational waves (HFGWs) remain largely unexplored~\cite{Aggarwal:2020olq}. Potential sources include exotic compact objects~\cite{Liebling:2012fv,Cardoso:2019rvt,Palenzuela:2017kcg,Giudice:2016zpa,Banks:2023eym}, primordial black holes~\cite{Wang:2019kaf,Anantua:2008am,Dolgov:2011cq,Dong:2015yjs}, phase transitions~\cite{Hasegawa:2019amx,Croon:2024mde,Kamionkowski:1993fg,Hindmarsh:2013xza,Ai:2025fqw}, inflationary and post-inflationary dynamics~\cite{Easther:2006vd,Dufaux:2007pt,Lozanov:2019ylm}, and cosmic strings~\cite{Servant:2023tua}.

The detection of GWs relies on the universal coupling of gravity to the stress--energy tensor $T^{\mu\nu}$ of matter and radiation~\cite{Weinberg:1965rz,Choi:1994ax}. The observable signals in existing GW experiments, however, often arise predominantly from either the electromagnetic or the mechanical response to this coupling\footnote{Recent studies of MAGO-type cavities show that both responses can contribute to the same electromagnetic mode~\cite{Berlin:2023grv,Gue:2026kga}.}. At nHz frequencies, Pulsar Timing Arrays exploit GW-induced perturbations to the propagation of electromagnetic fields, which manifest themselves as characteristic angular correlations in pulsar timing residuals~\cite{Detweiler:1979wn,Hellings:1983fr,NANOGrav:2023gor,EPTA:2023fyk}. The laser interferometers such as LIGO and Virgo primarily sense the tidal response of freely suspended test masses through the resulting differential optical phase shifts~\cite{LIGOScientific:2016aoc,KAGRA:2021vkt}. The Fermilab Holometer extends interferometric searches to MHz frequencies, where the finite light travel time along the interferometer arms becomes increasingly important~\cite{Rakhmanov:2008is,Holometer:2016qoh}.
In the presence of a background electromagnetic field, the coupling of GWs to the electromagnetic stress--energy tensor $T_{\rm EM}^{\mu\nu}$ gives rise to electromagnetic radiation through the inverse Gertsenshtein effect~\cite{Gertsenshtein1962,Boccaletti:1970pxw,Zeldovich1974,Raffelt:1987im,He:2023xoh}. Laboratory searches have exploited this effect using microwave cavities~\cite{Berlin:2021txa,Kim:2025izt}, axion helioscopes such as CAST~\cite{CAST:2017uph,Ejlli:2019bqj,Liu:2023mll}, and lumped-element detectors~\cite{Domcke:2022rgu,Pappas:2025zld} in static magnetic fields. On larger scales, astronomical observations can probe HFGWs through the same conversion mechanism in planetary~\cite{Liu:2023mll,Ito:2023nkq,Tian:2026jqy}, Galactic~\cite{Lella:2024dus,Tian:2026xeh}, extragalactic~\cite{Gupta:2026scx,Lecce:2026cqo}, and cosmological magnetic fields~\cite{Dolgov:2012be,Dolgov:2013pwa,Domcke:2020yzq}.
In the detector frame, a GW perturbs the field stored in a MAGO-type cavity both directly and through tidal motion of the walls, with the two contributions adding coherently in the signal mode~\cite{Berlin:2023grv,Gue:2026kga}.
In a solid, the coupling to the elastic stress $T_{\rm crystal}^{ij}$ allows the tidal field of a gravitational wave to drive collective vibrations near resonance~\cite{Weber:1960zz,Belgacem:2024lzi}. Quartz resonators utilize this mechanical response to search for HFGWs in the MHz band~\cite{Goryachev:2021zzn,Campbell:2023qbf}. At the quantum level, Tobar et al.~\cite{Tobar:2023ksi} proposed monitoring discrete changes in the occupation of an acoustic mode to identify signatures of single-graviton exchange, whereas Kahn et al.~\cite{Kahn:2023mrj} proposed searching for HFGWs through individual optical phonons excited in a crystal. However, the response frequencies of GWs is restricted by the phonon dispersion relation in a single collective excitation of the lattice.

We propose to search for HFGWs through the inverse graviton photoproduction (IGPP) on a target matter $X$, $g+X\to\gamma+X$~\cite{Voronov:1973kga,Ravndal:2001ij}, using the electromagnetic energy deposited by the outgoing photon $\gamma$. In this process, the graviton $g$ couples to both the stress--energy tensor of the target matter and the electromagnetic field, giving rise to the $s$- and $u$-channel matter exchange and the $t$-channel photon exchange, respectively. The electromagnetic interaction of the target further generates a mixed graviton--photon contact vertex. The electromagnetic and gravitational Ward identities necessitate coherently combining all four contributions into a single gauge-invariant amplitude~\cite{Choi:1994ax,Nieves:1998sg,Holstein:2006bh,Bjerrum-Bohr:2014lea}. We find that \(t\)-channel photon exchange dominates elastic conversion at small momentum transfers\footnote{In inelastic reactions without this forward enhancement, other channels may dominate. In the static limit, the leading $t$-channel amplitude corresponds to the inverse Gertsenshtein effect and describes graviton conversion in the screened electric field of an atom~\cite{Boccaletti:1970pxw,DeLogi:1977qe,Choi:1994ax}. In this case, the conversion probability scales both as the square of field strength and its coherent length. For comparison, an elementary charge produces a field of $5\times10^{11}\,\mathrm{V\,m^{-1}}\approx10^3c$ T at one Bohr radius, much larger than the laboratory magnetic field $B\sim 10$ T extending over coherent length of $\sim10$ m. While the field acts over atomic distances, but the conversion rates add over the atoms resolved by the momentum transfer. A tonne of liquid xenon contains $4.6\times10^{27}$ such targets, enhancing the sensitivity. See Appendix~\ref{app:cast-xenon-estimate} for details.}. For atoms in liquid targets considered here, this photon exchange produces a $1/q^2$ enhancement of $\dd\sigma/\dd q^2$ at momentum transfers $q$ large enough to overcome atomic screening but small enough for the nuclear charge to scatter coherently~\cite{Tsai:1973py,Abe:2020mcs,Angeli:2013epw,DeVries:1987atn}. When the accessible momentum transfers extend well above the screening scale, this enhancement favors forward scattering. In the energy ranges probed here, the maximum fractional energy loss, $2E_g/(m_X+2E_g)$, is small, so that $E_\gamma\simeq E_g$. Elastic conversion requires no internal excitation of the target and can therefore probe a broad range of GW frequencies.

In large underground dark matter and neutrino experiments, the same active medium can serve both as the conversion target and as the detection medium for the resulting electromagnetic energy deposition~\cite{Gao:2020wer,Dent:2020jhf,Cui:2022owf}. These experiments combine large exposures with the low backgrounds needed to identify rare electromagnetic energy deposits~\cite{XENON:2022ltv,PandaX:2024cic}. Liquid-xenon detectors measure scintillation and ionization~\cite{XENON:2024mlv,PandaX:2024med}, while liquid scintillator and water Cherenkov detectors collect light from the charged secondaries produced by the photon~\cite{Borexino:2017mly,Super-Kamiokande:2021jaq}. We use published data from XENONnT, PandaX-4T, and LZ~\cite{XENON:2026rbz,PandaX:2026rug,PandaX:2026qdp,LZ:2025zpw} to constrain the characteristic strain $h_c$ in the 1 keV to $\sim 1$ MeV range (($2.4\times10^{17}$--$2.4\times10^{20}\,\mathrm{Hz}$)). XENONnT yields the strongest 95\% upper limit in liquid xenon, $h_c<2.00\times10^{-27}$ at 72--73 keV. At MeV energies, we take advantage of the larger exposures of Borexino~\cite{BOREXINO:2025dbp} and Super-Kamiokande~IV~\cite{Super-Kamiokande:2021jaq}. Using the total observed counts and the adopted photon responses, we obtain $h_c<2.71\times10^{-29}$ at 6.4--6.6 MeV and $h_c<2.81\times10^{-31}$ at 66--68 MeV, respectively. These limits extend the laboratory reach beyond the CAST band~\cite{Ejlli:2019bqj,Liu:2023mll} to $1.89\times10^{22}\,\mathrm{Hz}$ and complement bounds inferred from astrophysical magnetic fields~\cite{Ito:2023fcr,Ito:2023nkq,Lella:2024dus,McDonald:2024nxj,Lecce:2026cqo}. The same process could be probed at lower energies with CDEX~\cite{CDEX:2018lau} and at higher energies with \mbox{IceCube} cascades~\cite{IceCube:2012jwm,IceCube:2020wum}.

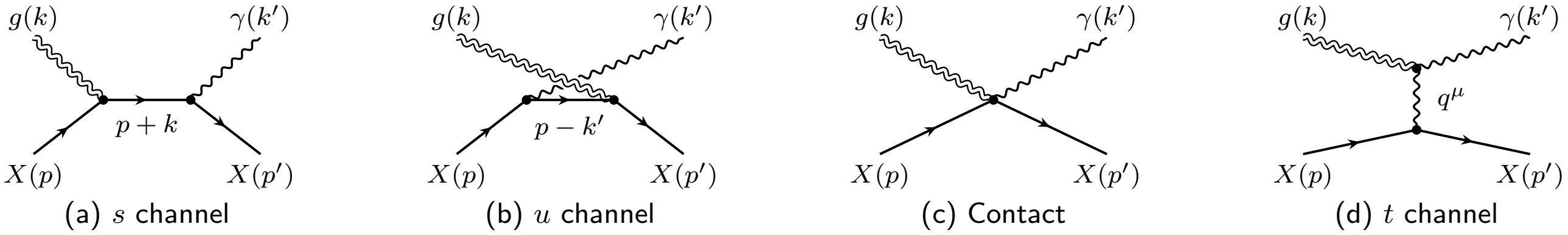
\begin{figure*}[tp]
\centering
\begingroup
\tikzset{
  conversion target/.style={line width=.75pt,
    postaction={decorate,decoration={markings,
      mark=at position .5 with {\arrow{Stealth[length=3.6pt,width=3.1pt]}}}}},
  conversion photon/.style={line width=.65pt,decorate,
    decoration={snake,amplitude=.85pt,segment length=4.2pt}},
  conversion graviton/.style={double,double distance=.95pt,line width=.47pt,decorate,
    decoration={snake,amplitude=.85pt,segment length=4.2pt}},
  conversion vertex/.style={circle,fill=black,inner sep=1.05pt},
  conversion picture/.style={x=27pt,y=25pt,font=\footnotesize},
}
\begin{minipage}[t]{.23\linewidth}\centering
\begin{tikzpicture}[conversion picture]
  \path[use as bounding box] (-1.83,-1.10) rectangle (1.83,1.20);
  \draw[conversion target] (-1.30,-.67) -- (-.50,0);
  \draw[conversion target] (-.50,0) -- (.50,0)
    node[midway,below=1pt] {$p+k$};
  \draw[conversion target] (.50,0) -- (1.30,-.67);
  \draw[conversion graviton] (-1.30,.77) -- (-.50,0);
  \draw[conversion photon] (.50,0) -- (1.30,.77);
  \node at (-1.30,1.01) {$g(k)$};
  \node at (1.30,1.01) {$\gamma(k')$};
  \node at (-1.30,-.94) {$X(p)$};
  \node at (1.30,-.94) {$X(p')$};
  \node[conversion vertex] at (-.50,0) {};
  \node[conversion vertex] at (.50,0) {};
\end{tikzpicture}\par
\small\sffamily (a) $s$ channel
\end{minipage}\hfill
\begin{minipage}[t]{.23\linewidth}\centering
\begin{tikzpicture}[conversion picture]
  \path[use as bounding box] (-1.83,-1.10) rectangle (1.83,1.20);
  \draw[conversion photon] (-.50,0) -- (1.30,.77);
  \draw[conversion graviton,white,line width=1.25pt] (-1.30,.77) -- (.50,0);
  \draw[conversion graviton] (-1.30,.77) -- (.50,0);
  \draw[conversion target] (-1.30,-.67) -- (-.50,0);
  \draw[conversion target] (-.50,0) -- (.50,0)
    node[midway,below=1pt] {$p-k'$};
  \draw[conversion target] (.50,0) -- (1.30,-.67);
  \node at (-1.30,1.01) {$g(k)$};
  \node at (1.30,1.01) {$\gamma(k')$};
  \node at (-1.30,-.94) {$X(p)$};
  \node at (1.30,-.94) {$X(p')$};
  \node[conversion vertex] at (-.50,0) {};
  \node[conversion vertex] at (.50,0) {};
\end{tikzpicture}\par
\small\sffamily (b) $u$ channel
\end{minipage}\hfill
\begin{minipage}[t]{.23\linewidth}\centering
\begin{tikzpicture}[conversion picture]
  \path[use as bounding box] (-1.83,-1.10) rectangle (1.83,1.20);
  \draw[conversion target] (-1.30,-.67) -- (0,0);
  \draw[conversion target] (0,0) -- (1.30,-.67);
  \draw[conversion graviton] (-1.30,.77) -- (0,0);
  \draw[conversion photon] (0,0) -- (1.30,.77);
  \node at (-1.30,1.01) {$g(k)$};
  \node at (1.30,1.01) {$\gamma(k')$};
  \node at (-1.30,-.94) {$X(p)$};
  \node at (1.30,-.94) {$X(p')$};
  \node[conversion vertex] at (0,0) {};
\end{tikzpicture}\par
\small\sffamily (c) Contact
\end{minipage}\hfill
\begin{minipage}[t]{.23\linewidth}\centering
\begin{tikzpicture}[conversion picture]
  \path[use as bounding box] (-1.83,-1.10) rectangle (1.83,1.20);
  \draw[conversion target] (-1.30,-.67) -- (0,-.37);
  \draw[conversion target] (0,-.37) -- (1.30,-.67);
  \draw[conversion photon] (0,.39) -- (0,-.37)
    node[midway,right=3pt] {$q^\mu$};
  \draw[conversion graviton] (-1.30,.77) -- (0,.39);
  \draw[conversion photon] (0,.39) -- (1.30,.77);
  \node at (-1.30,1.01) {$g(k)$};
  \node at (1.30,1.01) {$\gamma(k')$};
  \node at (-1.30,-.94) {$X(p)$};
  \node at (1.30,-.94) {$X(p')$};
  \node[conversion vertex] at (0,-.37) {};
  \node[conversion vertex] at (0,.39) {};
\end{tikzpicture}\par
\small\sffamily (d) $t$ channel
\end{minipage}
\par\endgroup
\caption{Tree diagrams for $g(k)+X(p)\to\gamma(k')+X(p')$. Double and single wavy lines denote gravitons and photons, respectively. The two orderings of the vertices on the target line give the $s$ and $u$ channels in (a) and (b). The matter and electromagnetic stress tensors generate the contact interaction in (c) and the $g\gamma\gamma$ vertex in (d), respectively.}
\label{fig:tree-conversion}
\end{figure*}

\section{IGPP and the atomic charge form factor}
\label{sec:screened-conversion}

In elastic inverse graviton photoproduction (IGPP),
$g(k)+X(p)\to\gamma(k')+X(p')$, the target $X$ recoils without internal excitation. In the laboratory frame,
$k^\mu=(E_g,\mathbf k)$, $p^\mu=(m_X,\mathbf 0)$,
$k'^\mu=(E_\gamma,\mathbf k')$, and
$p'^\mu=(m_X+T_X,\mathbf k-\mathbf k')$.
We use natural units $\hbar=c=1$ and the metric $\eta_{\mu\nu}=\mathrm{diag}(-1,1,1,1)$.
The four-momentum transfer is $q^\mu=k^\mu-k'^\mu=p'^\mu-p^\mu$.
Its invariant square satisfies
\[
 q^2\equiv q_\mu q^\mu=-t
 =2m_XT_X=4E_gE_\gamma\sin^2\frac{\theta}{2},
\]
where $\theta$ is the angle between $\mathbf k$ and $\mathbf k'$.
Energy conservation then gives
\begin{equation}
 E_\gamma=\frac{E_g}{1+(2E_g/m_X)\sin^2(\theta/2)},\qquad
 T_X=E_g-E_\gamma .
 \label{eq:lab-energy}
\end{equation}
The allowed range is $0\leq q^2\leq q_{\max}^2=4E_g^2/(1+2E_g/m_X)$.

The elastic charge response of a neutral atom is determined by the spatial distributions of its nuclear charge and bound electrons.
Let $F_N$ and $F_e$ denote the corresponding form factors, each normalized to unity at $q^2=0$.
The two distributions carry charges $Ze$ and $-Ze$, respectively, and enter the elastic amplitude with opposite signs~\cite{Abe:2020mcs}.
In units of $Ze$, the atomic charge form factor is
\begin{equation}
 \begin{aligned}
 F_{\rm atom}(q^2)&=F_N(q^2)-F_e(q^2)\\
 &=\exp\!\left(-\frac{q^2R_{\rm ch}^2}{6}\right)
   -\frac{\mu^2}{q^2+\mu^2}.
 \end{aligned}
 \label{eq:screen}
\end{equation}
The second line describes the nuclear charge by a Gaussian distribution with rms radius $R_{\rm ch}$, so that $F_N'(0)=-R_{\rm ch}^2/6$~\cite{DeVries:1987atn,Angeli:2013epw}. The electron cloud has screening length $\ascr=1/\mu$, with $\mu=\sqrt{\mathrm e}\,Z^{1/3}m_e/184$~\cite{Tsai:1973py}. In the static limit the charge matrix element is $J^0\simeq 2m_XZeF_{\rm atom}(q^2)$, independent of the target spin. For Xe, $^{12}\mathrm C$, and $^{16}\mathrm O$, the screening scales are $17.3$, $8.32$, and $9.16$~keV, respectively.
The corresponding nuclear charge radii of $4.80$, $2.4702$, and $2.6991$~fm~\cite{Angeli:2013epw} give $R_{\rm ch}^{-1}=41.1$, $79.9$, and $73.1$~MeV.

Expanding the metric about Minkowski spacetime,
$g_{\mu\nu}=\eta_{\mu\nu}+\kappa h_{\mu\nu}$ with $\kappa=\sqrt{32\pi G_N}$, gives the interaction Lagrangian to first order in the canonically normalized graviton field~\cite{Donoghue:1994dn,Choi:1994ax},
\begin{equation*}
 \mathcal L_{\rm int}=\frac{\kappa}{2}h_{\mu\nu}
 \left(T_X^{\mu\nu}+T_{\rm EM}^{\mu\nu}\right),
\end{equation*}
where $T_X^{\mu\nu}$ and $T_{\rm EM}^{\mu\nu}$ are the stress--energy tensors of the charged target and the electromagnetic field, respectively.
For $S=0$, $1/2$, or $1$, the tree-level amplitude contains four diagrams at order $\kappa Ze$ (Fig.~\ref{fig:tree-conversion}).
The part of $T_X^{\mu\nu}$ independent of $A_\mu$ generates the $gXX$ vertex.
Its two orderings with the $\gamma XX$ vertex along the target line give the $s$ and $u$ channels in panels (a) and (b), with $s=-(p+k)^2$ and $u=-(p-k')^2$.
The terms linear in $A_\mu$ generate the $g\gamma XX$ contact vertex in panel (c).
They arise from the covariant derivative $D_\mu=\partial_\mu+iZeA_\mu$ and, for $S=1$, also from the magnetic moment interaction~\cite{Bjerrum-Bohr:2014lea}.
In panel (d), the electromagnetic stress tensor generates the $g\gamma\gamma$ vertex, which couples the incident graviton to the outgoing photon and a virtual photon exchanged with the target.
The coherent elastic amplitude in the charge approximation is
\begin{equation}
 \mathcal M_S=F_{\rm atom}(q^2)
 \left(\mathcal M_s+\mathcal M_u+\mathcal M_{\rm c}+\mathcal M_t\right).
 \label{eq:tree-sum}
\end{equation}
The amplitudes in parentheses are calculated for charge $Ze$ using the interactions in Appendix~\ref{app:covariant-vertices}. Their sum satisfies both the electromagnetic and gravitational Ward identities~\cite{Choi:1994ax,Nieves:1998sg}. Its squared modulus includes the interference terms $2\operatorname{Re}(\mathcal M_i\mathcal M_j^*)$ for all six distinct pairs of diagrams. The common elastic form factor preserves both Ward identities and multiplies all contributions to the cross section by $|F_{\rm atom}(q^2)|^2$.

\begin{figure*}[tp]
 \centering
 \includegraphics[width=.98\textwidth]{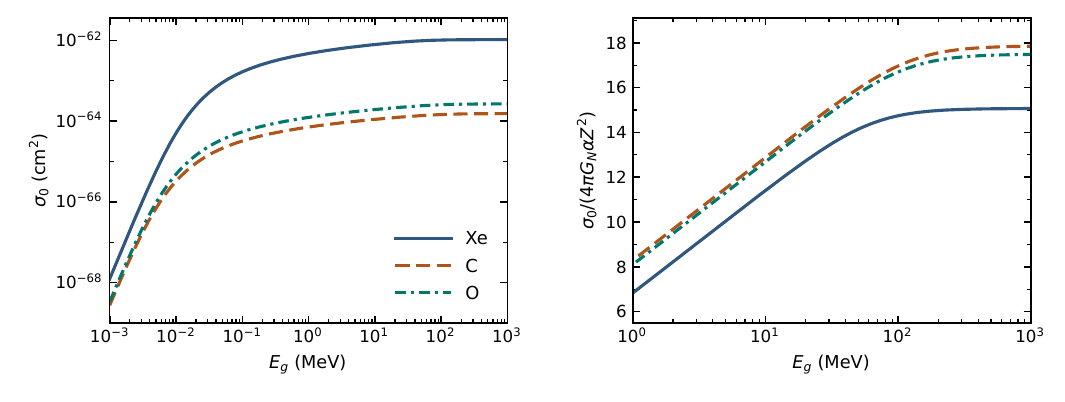}
 \caption{Coherent elastic IGPP on Xe, $^{12}\mathrm C$, and $^{16}\mathrm O$ with $(Z,m_X/\mathrm{GeV})=(54,122.30)$, $(6,11.178)$, and $(8,14.899)$, respectively. The left panel shows the cross section per atom. The right panel displays the cross section in units of $4\pi G_N\alpha Z^2$ on a linear vertical scale, showing the logarithmic growth and eventual saturation of the cross section. The curves use the scalar expression in Eq.~\eqref{eq:finite}. The three spin predictions coincide at the scale shown.}
 \label{fig:target-cross-sections}
\end{figure*}

Time reversal relates IGPP to graviton photoproduction, $\gamma+X\to g+X$~\cite{Ravndal:2001ij}.
At fixed $s$ and $t$, the two processes have identical unpolarized differential cross sections since the photon and graviton each have two helicities and the same center-of-mass momentum.
The elementary tree-level photoproduction amplitude factorizes into the Compton amplitude and a spin-independent factor $\mathcal H$~\cite{Holstein:2006bh,Bjerrum-Bohr:2014lea}.
With $\sigma_{\rm C}$ the unpolarized Compton cross section for the elementary target, the atomic cross section is
\begin{equation}
 \frac{\dd\sigma_S}{\dd t}
 =|F_{\rm atom}(q^2)|^2|\mathcal H|^2
 \frac{\dd\sigma_{\rm C}}{\dd t},
 \label{eq:integrated-spin-kernels}
\end{equation}
where $|\mathcal H|^2=G_Nm_X^2\cot^2(\theta/2)/(\alpha Z^2)$ and $\alpha=e^2/(4\pi)$.
Using $|\dd t/\dd\Omega|=E_\gamma^2/\pi$ gives the laboratory angular distribution
\begin{equation}
\begin{aligned}
 &\frac{\dd\sigma_S}{\dd\Omega}
 =G_N\alpha Z^2|F_{\rm atom}(q^2)|^2
 \left(\frac{E_\gamma}{E_g}\right)^2\\
 &\times\left[
 K(\theta)+\cos^2\frac{\theta}{2}
 \begin{cases}
  0, & S=0,\\
  T_X/m_X, & S=\tfrac12,\\
  \tfrac{8T_X}{3m_X}
  \bigl(1+\tfrac{T_X}{m_X}\sin^2\frac{\theta}{2}\bigr),
     & S=1
 \end{cases}
 \right],
\end{aligned}
\label{eq:finite}
\end{equation}
where $K(\theta)=\tfrac12(1+\cos^2\theta)\cot^2(\theta/2)$. Figure~\ref{fig:target-cross-sections} shows the integrated cross sections for the atomic targets used in the experiments discussed below.

The forward singularity of the vacuum cross section, encoded in the factor $\cot^2(\theta/2)$ in Eq.~\eqref{eq:finite}, originates from $t$-channel photon exchange. As $q\equiv\sqrt{-t}\to0$ at fixed $E_g>0$, the target propagator denominators $s-m_X^2=2m_XE_g$ and $u-m_X^2=-2m_XE_\gamma$ remain nonzero, and the contact amplitude is regular.
In the $t$ channel, the photon propagator contributes $1/q^2$ and the field strength at the $g\gamma\gamma$ vertex supplies one power of $q$.
The corresponding contribution to the atomic amplitude scales as $F_{\rm atom}(q^2)/q$ at small $q$.

Every spin-dependent term in Eq.~\eqref{eq:finite} contains $T_X/m_X=q^2/(2m_X^2)$. Using $|\dd\Omega/\dd q^2|=\pi/E_\gamma^2$, the three cross sections therefore reduce at $q\ll m_X$ to
\begin{equation}
 \begin{aligned}
 \frac{\dd\sigma_S}{\dd q^2}
 &\simeq 4\pi G_N\alpha Z^2\,\frac{|F_{\rm atom}(q^2)|^2}{q^2}\\
 &\quad\times\left(1-\frac{q^2}{q_{\max}^2}\right)
 \frac{1+\cos^2\theta}{2}.
 \end{aligned}
 \label{eq:transfer-exact}
\end{equation}
At low energies, $q\leq q_{\max}\simeq 2E_g\ll m_X$. As $E_g$ increases, the finite nuclear charge radius suppresses coherent scattering at $q\gtrsim R_{\rm ch}^{-1}$. Since $R_{\rm ch}^{-1}\ll m_X$ for all three targets in Fig.~\ref{fig:target-cross-sections}, the dominant momentum transfers satisfy $q\ll m_X$ even for $E_g\gtrsim m_X$. The spin-dependent terms in Eq.~\eqref{eq:finite} are therefore small over the region that contributes most of the cross section. This explains that the three spin predictions nearly coincide.

The energy dependence of the total cross section is governed by atomic screening and the finite nuclear charge radius.
For $E_g\ll m_X$, integrating Eq.~\eqref{eq:finite} over the solid angle gives
\begin{equation}
 \sigma_S\simeq G_N\alpha Z^2\int\dd\Omega\,
 K(\theta)\,|F_{\rm atom}(q^2)|^2,
 \label{eq:sigma}
\end{equation}
with $q^2$ evaluated at each angle using Eq.~\eqref{eq:lab-energy}. For $2E_g\ll\mu$, the electron cloud screens the nuclear charge over the entire kinematically allowed range.
Charge neutrality implies $F_{\rm atom}(q^2)\propto q^2$ at small $q$, so that $\dd\sigma_S/\dd q^2\propto q^2$ as $q\to0$. Since $q$ scales with $E_g$ at fixed angle, Eq.~\eqref{eq:sigma} gives $\sigma_S\propto E_g^4$. For $\mu\ll 2E_g\ll R_{\rm ch}^{-1}$, the full nuclear charge contributes coherently over an increasingly broad range of momentum transfers.
The $1/q^2$ dependence in Eq.~\eqref{eq:transfer-exact} gives nearly equal contributions per decade in $q^2$, so the total cross section grows logarithmically with $E_g$. At higher energies, the finite nuclear charge radius suppresses coherent scattering at $q\gtrsim R_{\rm ch}^{-1}$. The range of momentum transfers that contributes appreciably to the cross section then becomes nearly independent of $E_g$, and the total cross section approaches a constant.

\begin{samepage}
Integrating Eq.~\eqref{eq:transfer-exact} over $q^2$ with the form factor in Eq.~\eqref{eq:screen} gives the following approximations for the three scaling regimes,
\begin{equation}
 \frac{\sigma_S}{4\pi G_N\alpha Z^2}\simeq
 \begin{cases}
  \dfrac{1}{10}\left(\dfrac{2E_g}{\mu}\right)^4,
    & 2E_g\ll\mu,\\[6pt]
  \ln\dfrac{4E_g^2}{\mu^2}-\dfrac{8}{3},
    & \mu\ll 2E_g\ll R_{\rm ch}^{-1},\\[6pt]
  \ln\dfrac{3}{\mu^2R_{\rm ch}^2}-1-\gamma_{\rm E},
    & 2E_g\gg R_{\rm ch}^{-1},
 \end{cases}
 \label{eq:charge-limits}
\end{equation}
where $\gamma_{\rm E}$ is the Euler--Mascheroni constant.
\end{samepage}

The xenon data probe both quartic and logarithmic growth, whereas the carbon data probe only the latter. For oxygen, $q_{\max}$ reaches $155$~MeV at $E_g=78$~MeV, where the cross section is approaching saturation.
The event rates in Sec.~\ref{sec:detector-rate} use the full form factor in Eq.~\eqref{eq:screen} throughout.

It is worthy noting that, if the target is excited or breaks up, small momentum transfer no longer guarantees $E_\gamma\simeq E_g$. For inelastic conversion $g+X\to\gamma+Y$, with $M_Y$ the invariant mass of the recoiling system, energy--momentum conservation gives $ E_g-E_\gamma=({M_Y^2-m_X^2+q^2})/{2m_X}.
$ For $M_Y>m_X$ the energy transfer remains nonzero at $q^2=0$. The $t$ channel probes a transition current whose strength is no longer fixed by the charge. If the graviton excites a state $R$ that decays to $\gamma+Y$, the $s$ channel can dominate near $s=M_R^2$. See Sec.~\ref{sec:conclusions} for its phenomenological discussions.

\section{Large Underground Experiments}
\label{sec:detector-rate}
\label{sec:public-er}

\begin{figure*}[tp]
 \centering
 \begin{minipage}[t]{0.48\textwidth}
  \centering
  \includegraphics[width=\linewidth]{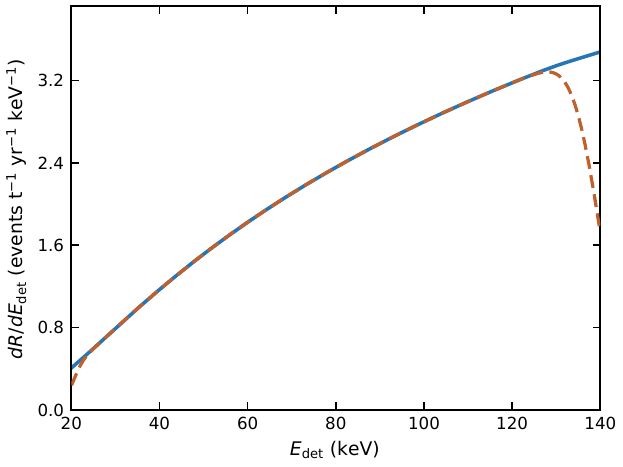}
 \end{minipage}\hfill
 \begin{minipage}[t]{0.48\textwidth}
  \centering
  \includegraphics[width=\linewidth]{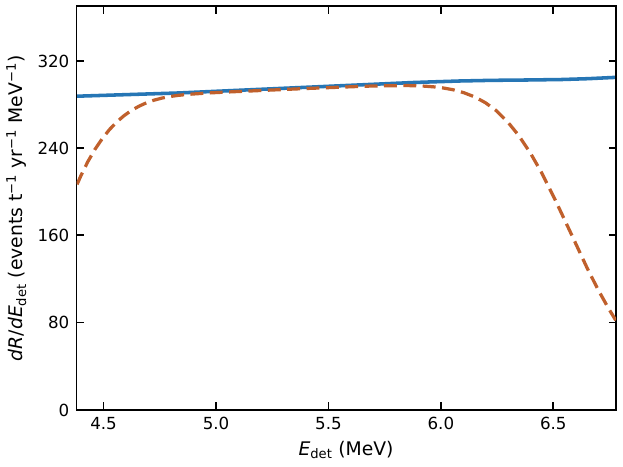}
 \end{minipage}
 \caption{Predicted differential event rates after event reconstruction. The orange dashed curves assume constant $h_c$ within the incident energy bands, with $\hc=0$ elsewhere. The blue solid curves extend the same constant strain beyond both band edges. \textbf{Left}: For PandaX-4T Run~0+1 at $h_c=10^{-27}$ over 20--140~keV, with the response of each run applied separately. \textbf{Right}: For Borexino at $h_c=10^{-27}$ over 4.4--6.8~MeV, with the single-photon response. For display, each reconstructed energy bin is divided into ten intervals of 0.1~keV in the left panel and 0.004~MeV in the right panel. }
 \label{fig:benchmark-spectra}
\end{figure*}

Own to the large exposures with the low backgrounds needed to identify rare electromagnetic energy deposits~\cite{XENON:2022ltv,PandaX:2024cic}, the large underground experiments is ideal place to look for the HFGWs via the IGPP. At keV energies, the dual-phase liquid-xenon detectors XENONnT, PandaX-4T, and LZ combine low thresholds with the large $Z^2$ enhancement from coherent scattering within each nucleus, as mentioned in last section. The outgoing photon transfers its energy to electrons in the liquid, producing prompt scintillation ($S_1$) and ionization. The ionization electrons drift to the liquid surface and are extracted into the gas, where they produce a delayed electroluminescence pulse ($S_2$). The reconstructed electronic-recoil energy follows from the total number of scintillation photons $n_\gamma$ and ionization electrons $n_e$~\cite{XENON:2022ltv,PandaX:2026rug,LZ:2025zpw}, $E_{\rm det}\simeq W(n_\gamma+n_e)$, where $W$ is the mean energy per quantum in liquid xenon.

At MeV energies, the large exposures of Borexino and Super-Kamiokande~IV (SK-IV) compensate for the smaller nuclear charges of carbon and oxygen. In Borexino, charged secondaries from a photon produced on $^{12}\mathrm C$ excite the liquid scintillator. The photoelectron count $N_{\rm pe}$, normalized to the number of operating photomultiplier tubes, gives $E_{\rm det}/\mathrm{MeV}\simeq N_{\rm pe}/500$~\cite{BOREXINO:2025dbp}. In SK-IV, photons produced on $^{16}\mathrm O$ generate relativistic electrons and positrons through Compton scattering and pair production. SK-IV reconstructs the electron-equivalent kinetic energy from the corrected number of photomultiplier tubes that register Cherenkov light~\cite{Super-Kamiokande:2023jbt}. Since elastic IGPP emits no neutron, we use the electronlike sample in Region~V, which accepts events with zero or multiple neutron tags~\cite{Super-Kamiokande:2021jaq}.

For a monochromatic GW of frequency $f=E_g/(2\pi)$, the recoil-induced spread in photon energy is much smaller than the detector resolution in all three media (Appendix~\ref{app:photon-moments}). The detector response therefore determines the width of the reconstructed signal to a good approximation. Folding the differential cross section $\dd\sigma_X/\dd E_\gamma$ with the incident graviton flux gives the differential conversion rate per atom. In the liquid targets consider here, the differential event rate per atom is given by the convolution between Eq. (\ref{eq:integrated-spin-kernels}) incident graviton flux,
\begin{equation}
 \frac{\dd R_X}{\dd E_\gamma}=\int\dd E_g\,
 \frac{\dd\Phi_g}{\dd E_g}
 \frac{\dd\sigma_X(E_g,E_\gamma)}{\dd E_\gamma},
 \label{eq:photon-spectrum}
\end{equation}
where the ${\dd\sigma_X}/{\dd E_\gamma} $ for given target X is $2m_X\frac{\dd\sigma_X}{\dd q^2}$ evaluated at $q^2=2m_X(E_g-E_\gamma)$. For a stationary, isotropic, unpolarized gravitational-wave background of characteristic strain $\hc(f)$, the energy density per logarithmic frequency interval is
\begin{equation}
 \frac{\dd\rho_{\mathrm{gw}}}{\dd\ln f}
 =\frac{\pi}{4G_N}f^2\hc^2(f).
 \label{eq:rho}
\end{equation}
The differential flux incident on a target from all directions therefore equals the number density per unit $E_g$,
\begin{equation}
 \frac{\dd\Phi_g}{\dd E_g}
 =\frac{1}{E_g^2}\frac{\dd\rho_{\mathrm{gw}}}{\dd\ln E_g}
 =\frac{\hc^2(f)}{16\pi G_N}.
 \label{eq:energyflux}
\end{equation}
To predict the measured spectrum, we fold above event rate with the detector response, including event selection. For given data set  $r$, $\mathcal P_r(E_{\rm det}\mid E_{\rm vis})$ is the probability density in reconstructed energy after selection, normalized per event of visible energy $E_{\rm vis}$. With $N_X$ target atoms in a mass $M$, the differential rate per unit mass and live time is
\begin{align}
 \frac{\dd R_r}{\dd E_{\rm det}}
 &=
 \left(\frac{N_X}{M}\right)_r
 \int \dd E_g\,\frac{\dd\Phi_g}{\dd E_g}
 \int_{E_g-T_{\max}}^{E_g}\dd E_\gamma
 \nonumber\\[-2pt]
 &\quad\times
 \frac{\dd\sigma_X(E_g,E_\gamma)}{\dd E_\gamma}
 \,\mathcal P_r(E_{\rm det}\mid E_{\rm vis}) .
 \label{eq:detected-rate}
\end{align}
For xenon, the maximum recoil energy at $E_g=1$~MeV is $16.4$~eV, well below the $1$~keV bin width. For fully contained photons we therefore set $E_{\rm vis}=E_g$, and the integral over $E_\gamma$ in Eq.~\eqref{eq:detected-rate} reduces to $\sigma_X(E_g)\mathcal P_r(E_{\rm det}\mid E_g)$. For Borexino and SK-IV, we retain the full photon energy spectrum and set $E_{\rm vis}=E_\gamma$, neglecting the light from nuclear recoils (Appendix~\ref{app:photon-moments}).
Integrating the response over the reconstructed energy bin $i$ with boundaries $E_{ri}^-$ and $E_{ri}^+$ gives the probability of recording a selected event in that bin,
\begin{equation}
\begin{aligned}
 P_{ri}(E_{\rm vis})
 &=\int_{E_{ri}^-}^{E_{ri}^+}\dd E_{\rm det}\,
 \mathcal P_r(E_{\rm det}\mid E_{\rm vis})\\
 &=\int_{E_{ri}^-}^{E_{ri}^+}\dd E_{\rm det}\,
 \epsilon_r(E_{\rm det})\,p_r(E_{\rm det}\mid E_{\rm vis}) .
\end{aligned}
 \label{eq:migration}
\end{equation}
Here the second equality holds when a selection efficiency $\epsilon_r$ specified in reconstructed energy multiplies a normalized energy response $p_r$. If the response already includes selection, we use the first line directly. At the detector level, the normalized energy response $p_r$ simulate the energy resolution
of the detectors by assuming a Gaussian smearing for the visible energy, with given mean and variance for each data sets. Summing over the exposures $(MT)_r$ of the individual experiment, we obtain the expected number of signal events,
\begin{equation}
 s_i=\sum_r (MT)_r\int_{E_{ri}^-}^{E_{ri}^+}
 \dd E_{\rm det}\,\frac{\dd R_r}{\dd E_{\rm det}} .
 \label{eq:expected-count}
\end{equation}

\begin{table*}[tp]
 \caption{Data samples and exposures for the strain limits. Exposures refer to the fiducial mass except in Borexino. The Borexino exposure refers to the 5~m radius sphere in which photons were generated, since the response already includes the fiducial cut.}
 \label{tab:detector-samples}
 \begin{ruledtabular}
 \begin{tabular}{lcccc}
 Detector and sample & Exposure ($\mathrm{t\,yr}$) & Reconstructed window & $\Delta E_{\rm det}$ & Observed events\\
 \hline
 XENONnT SR0 and SR1b & $2.459$ & 1--140 keV & 1 keV & $24\,844$\\
 PandaX-4T Run~0+1 & $1.728$ & 20--140 keV & 1 keV & $25\,923$\\
 PandaX-4T Run~2 & $1.919$ & 20--1000 keV & 1 keV & $549\,681$\\
 LZ WS2022 and WS2024 & $4.20$ & 1--20 keV & 1 keV & $2258$\\
 Borexino solar-axion sample & $5\,028$ & 4.38--6.78 MeV & 0.04 MeV & $1341$\\
 Super-Kamiokande IV Region V & $182\,963$ & 16--78 MeV & 2 MeV & $250$
 \end{tabular}
 \end{ruledtabular}
\end{table*}

In Table~\ref{tab:detector-samples}, we summarizes the exposures, reconstructed energy ranges, and detector responses for the selected experiments and data. For PandaX-4T Runs~0 and~1, we use the electronic-recoil spectra from the $4\beta$ search~\cite{PandaX:2026rug,PandaX-4T:2024fls}. We use the same efficiency $\epsilon=0.9974-0.036\exp[-0.082(E_{\rm det}/\mathrm{keV}-20)]$ for both runs. The coefficients in Table~1 of Ref.~\cite{PandaX:2026rug} determine the Gaussian mean and width for each runs. The nominal efficiency curve for PandaX-4T Run~2 is unavailable~\cite{PandaX:2026qdp}. We therefore give a reference limit assuming unit acceptance before the energy cut. We approximate the Run~2 energy response by a Gaussian centered at $E_{\rm vis}$. We fit the energy dependence of its width to the widths of the features at 64.3, 164, and 236~keV in Ref.~\cite{PandaX:2026qdp} and extrapolate the fit up to $1$~MeV, obtaining
\begin{equation}
 \frac{\sigma_E}{\mathrm{keV}}=0.3192\sqrt{x}+0.005100x,
 \qquad x=\frac{E_{\rm vis}}{\mathrm{keV}} .
 \label{eq:run2-resolution-benchmark}
\end{equation}
In the left panel of Figure~\ref{fig:benchmark-spectra}, we shows the IGPP spectrum for PandaX-4T Runs~0 and~1. For the dashed curve, we take $\hc=10^{-27}$ over the incident energy range 20--140~keV and zero elsewhere. For the solid curve, we extend the same constant strain beyond both ends of this range. The two spectra nearly coincide in the interior, where the rate rises with the cross section for xenon. Near either edge, finite energy resolution allows photons produced by gravitons outside the incident band to contribute to the reconstructed spectrum. Including these events increases the expected signal in the 20--140~keV window. For XENONnT, we use the exposures and efficiencies of SR0 and SR1b separately~\cite{XENON:2022ltv,XENON:2026rbz}. For both runs we adopt a Gaussian response with the mean and variance of the SR0 calibration~\cite{XENON:2024mlv}, extrapolated below 2.82~keV. With $x=E_{\rm vis}/\mathrm{keV}$, the mean and variance are given by
\begin{align}
 \frac{\mu}{\mathrm{keV}}&=x[1+0.020\arctan(0.017x)],\nonumber\\
 \sigma^2&=\omega^2\left(1-\frac{2}{\pi}\frac{\delta^2}{1+\delta^2}\right),
 \label{eq:xenonnT-moments}
\end{align}
with $\frac{\omega}{\mathrm{keV}}=0.3842\sqrt{x}+0.00477x,\,
 \delta=1.72x^{-0.169}.$ 
For LZ, the published efficiencies as functions of deposited energy already include the 0--20~keV cut on reconstructed energy~\cite{LZ:2025zpw,LZData2026}. We thus normalize the Gaussian response over this interval before applying the efficiencies and the 1~keV threshold. The Gaussian has mean $E_{\rm vis}$ and width proportional to $\sqrt{E_{\rm vis}}$, with $\sigma_E=1.11$ and $1.45$~keV at 14.4~keV for WS2022 and WS2024, respectively.

For Borexino, we use the published response template $p_0$ for a 5.49~MeV photon, normalized per generated photon~\cite{BOREXINO:2025dbp,Borexino:2017uhp}. Since the template includes the fiducial cut, we use the exposure corresponding to the volume in which the photons were generated. The selection efficiency is $17.46\%$ before the energy cut and $17.40\%$ after it. Before this cut, the selected events have a mean energy of 5.34~MeV and a width of 0.297~MeV. For other photon energies we assume $\mathcal P(E_{\rm det}\mid E_\gamma)=p_0(E_{\rm det}/a)/a$, where $a=E_\gamma/(5.49\,\mathrm{MeV})$. As an illustration, in the right panel of Figure~\ref{fig:benchmark-spectra} shows the corresponding spectra for Borexino. The differential graviton flux is constant for fixed $\hc$, and the cross section for carbon varies slowly over 4.4--6.8~MeV. The predicted rate is therefore nearly flat in the center of the window. The photon response shifts the mean reconstructed energy below $E_\gamma$, so the two curves differ most at the upper edge. Extending the incident spectrum beyond 4.4--6.8~MeV increases the expected signal in the 4.38--6.78~MeV reconstructed energy window.
For SK-IV, we estimate the photon efficiency in Region~V by multiplying the prompt inverse-beta-decay acceptance by the probability of zero accidental neutron tags~\cite{Super-Kamiokande:2021jaq}. We evaluate the efficiency at $E_{\rm det}$ and use a Gaussian centered at $E_\gamma$ with the variance inferred from the electron energy resolution~\cite{Super-Kamiokande:2023jbt},
\begin{equation}
 \sigma_E^2
 =[-0.05525+0.3162\sqrt{x}+0.04572x]^2\,\mathrm{MeV}^2 ,
 \label{eq:mev-sk-variance}
\end{equation}
where $x=(E_\gamma+0.511\,\mathrm{MeV})/\mathrm{MeV}$.

\begin{figure*}[tp]
 \centering\includegraphics[width=0.86\textwidth]{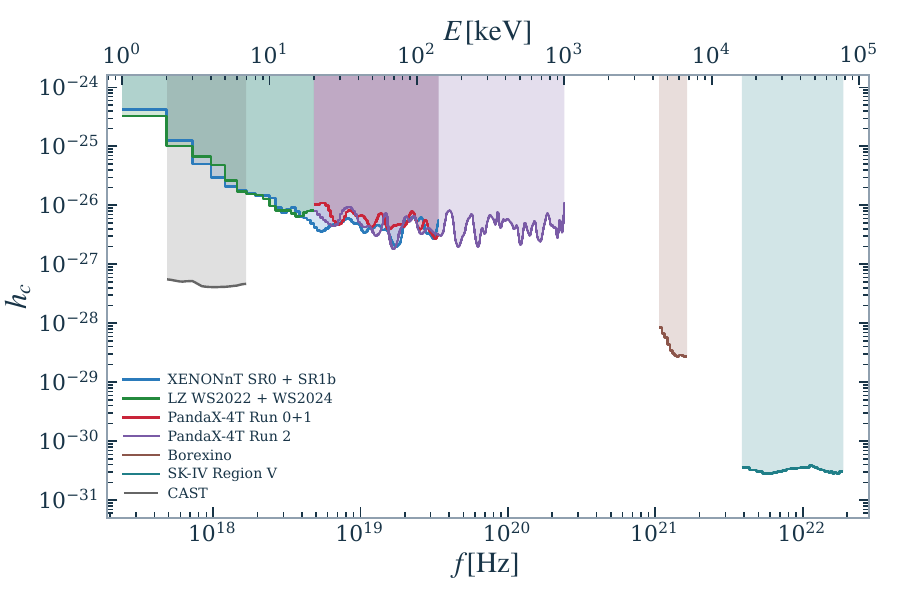}
 \caption{Upper limits on $h_c$ as a function of frequency (bottom axis) or graviton energy (top axis). Each step gives the nominal 95\% upper limit after profiling over the strain amplitudes in all other incident energy bins. The shading indicates the region excluded by each sample separately. The solid xenon curves show the spectral fits, including the PandaX-4T Run~0+1 sample (red) and the Run~2 reference with unit acceptance before the energy cut (purple). The two MeV curves use event counts in the windows defined in Sec.~\ref{sec:strain-limits}. The gray curve gives the 95\% CAST limit from Ref.~\cite{Ejlli:2019bqj}.}
 \label{fig:detector-limits}
\end{figure*}

\section{Statistical Analysis and Strain Limits}
\label{sec:strain-limits}

Using the data from both the dark matter and neutrino experiments, we constrain $h_c(f)$ over the keV to MeV scale. Since the spectral shape of the HFGW background is generally unknown, we allow the characteristic strain to vary independently from one incident energy bin to another. We divide the incident energy range of each data sample into bins $k$ of width $\Delta E_g=1$~keV for xenon, $0.2$~MeV for Borexino, and $2$~MeV for SK-IV, respectively. Within bin $k$ we take $h_c=h_{c,k}$ to be constant. The finite energy resolution allows gravitons in different incident bins to contribute to the same reconstructed energy bin. Since the differential graviton flux is proportional to $h_c^2$ in Eq.~\eqref{eq:energyflux}, the expected count in reconstructed bin $i$ is
\begin{equation}
 \lambda_i(\bm h)=b_i+\sum_k K_{ik}h_{c,k}^2 ,
 \label{eq:strain-response}
\end{equation}
where $\bm h$ denotes the vector of strains and $b_i$ is the expected background. We obtain each column $K_{ik}$ of the response matrix by restricting the incident energy integral in Eq.~\eqref{eq:detected-rate} to bin $k$ and evaluating Eq.~\eqref{eq:expected-count} per unit $h_{c,k}^2$. 

For each data set we construct the Poisson statistic~\cite{Baker:1983tu}
\begin{equation}
 \chi^2(\bm h)=2\sum_i\left[
 \lambda_i(\bm h)-n_i+n_i\ln\frac{n_i}{\lambda_i(\bm h)}
 \right],
 \label{eq:poisson-deviance}
\end{equation}
where $n_i$ is the observed count and the logarithmic term vanishes for $n_i=0$. To constrain the strain in bin $k$, we fix $h_{c,k}=h$ and minimize $\chi^2$ over the strains in all other incident bins. Subtracting the global minimum gives the profile likelihood ratio statistic
\begin{equation}
 \Delta\chi^2_{k}(h)=
 \min_{\substack{h_{c,k}=h}}\chi^2(\bm h)
 -\min\chi^2(\bm h).
 \label{eq:profile-strain}
\end{equation}
We report the upper solution of $\Delta\chi^2_{k}(h)=3.84$ as the 95\% upper limit.

For each of the four xenon data sets, we fit the full reconstructed energy spectrum with the backgrounds fixed at each run. Finite energy resolution spreads the signal from bin $k$ over neighboring reconstructed bins, whose counts and backgrounds jointly determine the sensitivity of a spectral fit. In the PandaX-4T $4\beta$ data, only $11.7\%$ of the selected signal from 64--65~keV remains in the corresponding reconstructed bin, weakening the upper limit on $h_c$ by 2.22 times that obtained by assigning all signal events to this bin.


For Borexino and SK-IV, we use the total count $N_j$ in a window $W_j$ extending from the 5th to the 95th percentile of the selected signal from bin $j$, including both boundary bins in full. We analyze each window separately because neighboring windows overlap. We allow the signal to account for all observed events, so Eq.~\eqref{eq:poisson-deviance} contains a single term with $n_i=N_j$ and mean $\sum_k C_{jk}h_{c,k}^2$, where $C_{jk}=\sum_{i\in W_j}K_{ik}$. At the upper endpoint, the contribution $C_{jj}h^2$ alone exceeds $N_j$. Since every other contribution is nonnegative, the conditional minimum then occurs at zero additional signal in the window.

Figure~\ref{fig:detector-limits} compares the  95\% upper limits on $h_c$ from the six samples with the 95\% limit from CAST~\cite{Ejlli:2019bqj}. The xenon limits improve rapidly above threshold as both the screened cross section and the detection efficiency increase. The XENONnT limit reaches its minimum, $2.00\times10^{-27}$, at 72--73~keV. The PandaX-4T Run~2 reference reaches $1.82\times10^{-27}$ at 69--70~keV and extends to 1~MeV under the unit-acceptance assumption of Sec.~\ref{sec:public-er}.

The low-energy xenon spectra overlap the X-ray band of CAST. In CAST the conversion amplitude builds up coherently along the magnet bore. In xenon, conversions on individual atoms add incoherently. The gray curve in Fig.~\ref{fig:detector-limits} is from~\cite{Ejlli:2019bqj}, spans $(0.49\text{--}1.68)\times10^{18}\,\mathrm{Hz}$ (approximately 2--7~keV), with 95\% limits of $(4.1\text{--}5.6)\times10^{-28}$.

The CAST curve lies below the xenon limits throughout this overlap. At $f\simeq10^{18}\,\mathrm{Hz}$ ($E_g\simeq4.14$~keV), the CAST limit is about $4.1\times10^{-28}$. In the 4--5~keV incident bin, XENONnT and LZ give $2.99\times10^{-26}$ and $4.87\times10^{-26}$, respectively. These xenon limits are nominal 95\% endpoints for 1~keV bins. The CAST result retains the bandwidth, angular acceptance assumptions, and 95\% confidence level of Ref.~\cite{Ejlli:2019bqj}.

At higher frequencies, Borexino covers $(1.06\text{--}1.64)\times10^{21}\,\mathrm{Hz}$ and SK-IV covers $(3.87\text{--}18.9)\times10^{21}\,\mathrm{Hz}$. The Borexino limit reaches $2.71\times10^{-29}$ at 6.4--6.6~MeV. Its energy dependence reflects both the falling event counts toward the upper end of the spectrum and the variation in window acceptance. The SK-IV limits range from $2.81\times10^{-31}$ to $3.80\times10^{-31}$, with the minimum at 66--68~MeV.


\section{Conclusions and Discussion}
\label{sec:conclusions}

We have proposed a search for HFGWs in large underground experiments through elastic IGPP, $g+X\to\gamma+X$. Since the target recoils without internal excitation, the graviton energy need not match a discrete transition energy. The outgoing photon carries nearly the full incident energy over a broad range of GW frequencies. The graviton couples to the stress--energy tensors of both the target and the electromagnetic field. Summing all four tree-level amplitudes coherently, we find that $t$-channel photon exchange dominates at small momentum transfers above the atomic screening scale for all three target spins. In the static limit, this contribution reproduces the inverse Gertsenshtein effect in the screened atomic electric field. By measuring the energy deposited by the outgoing photon, large liquid targets thus probe a broad range of GW frequencies. Using the reconstructed energy spectra from PandaX-4T, XENONnT, LZ, Borexino, and SK-IV, we obtain 95\% upper limits on $h_c$ in frequency bands ranging from $\sim10^{17}$ to $\sim10^{22}$ Hz frequency scale.

At lower energies, a search with a germanium detector such as CDEX-10 would require a treatment of lattice correlations and the photon response near threshold~\cite{CDEX:2018lau,CDEX:2026kdd}. The coupling to matter also allows inelastic processes, $g+X\to\gamma+Y$, in which the $s$ channel can dominate near a nuclear resonance. In KamLAND, carbon breakup via $g+{}^{12}\mathrm C\to\gamma+n+{}^{11}\mathrm C$ could yield a prompt photon followed by a delayed $2.2$~MeV photon from neutron capture on hydrogen~\cite{KamLAND:2022ptk,Gong:2025ves}. At GeV to PeV energies, inelastic and deep-inelastic scattering on oxygen can compete with elastic IGPP. In IceCube, the outgoing photon and the accompanying hadrons would contribute to the same cascade~\cite{IceCube:2020wum}.

\section*{Note added} 


As we finalized this manuscript, Figueroa \textit{et al.}~\cite{Figueroa:2026xwl} independently reported HFGW limits from graviton-to-photon conversion in atomic electric fields using XENONnT and PandaX-4T data. Our IGPP approach retains exact recoil kinematics and interference between amplitudes arising from graviton--matter and graviton--photon couplings. With the same atomic charge form factor, our differential cross sections for target spins $0$, $1/2$, and $1$ reduce to their Eq.~(1) in the static limit. We also analyze LZ data and extend the search to $78$~MeV with the neutrino detectors Borexino and Super-Kamiokande~IV. We discuss how IceCube could probe inelastic graviton scattering at $E_g\sim100$~GeV.

\section*{Acknowledgments} ~~L.W. is supported by the National Natural Science Foundation of China (NNSFC) under grant No. 12335005. B.Z. is supported by the NSFC under Grant No. 12275232 and was the Shandong Province Young Scientists Fund Project (classA) (No. ZR2025QA20).

\appendix
\section{Tree-level amplitudes and elastic cross sections}
\label{app:covariant-vertices}

\subsection{Interaction vertices and the full tree amplitude}

The elementary target in Fig.~\ref{fig:tree-conversion} carries charge $e_X=Ze$. In the electric monopole approximation, the elastic amplitude for a neutral atom is the sum of the four point-target amplitudes multiplied by $F_{\rm atom}(q^2)$, as in Eq.~\eqref{eq:tree-sum}. For $\mu\ll q\ll R_{\rm ch}^{-1}$, the electron contribution is small and the $Z$ proton charges add coherently. At fixed kinematics the charge contribution to the cross section is then $Z^2$ times that of a unit charge. The vector field has a magnetic coupling, while the atomic response retains only the electric monopole. With signature $(-,+,+,+)$, $g_{\mu\nu}=\eta_{\mu\nu}+\kappa h_{\mu\nu}$ and $h=\eta^{\mu\nu}h_{\mu\nu}$. The matter Lagrangians in $\sqrt{-g}\,\mathcal L_X$ are
\begin{align}
 \mathcal L_0={}&-g^{\mu\nu}(D_\mu\phi)^*D_\nu\phi-m_X^2|\phi|^2,\nonumber\\
 \mathcal L_{1/2}={}&\frac{i}{2}\bar\psi\gamma^a e_a{}^\mu
 \overleftrightarrow D_\mu\psi-m_X\bar\psi\psi,\nonumber\\
 \mathcal L_1={}&-\frac12 g^{\mu\rho}g^{\nu\sigma}
 \mathcal B_{\mu\nu}^*\mathcal B_{\rho\sigma}
 -m_X^2 g^{\mu\nu}B_\mu^*B_\nu\nonumber\\
 &+i e_X F_{\mu\nu}g^{\mu\rho}g^{\nu\sigma}B_\rho^*B_\sigma .
 \label{eq:matter-actions}
\end{align}
The covariant derivative $D_\mu$ contains $i e_X A_\mu$ and, for $\psi$, the torsion-free spin connection. In the Dirac Lagrangian of Eq.~\eqref{eq:matter-actions}, $e_a{}^\mu$ denotes the inverse tetrad and the gamma matrices satisfy $\{\gamma^a,\gamma^b\}=-2\eta^{ab}$. For the charged vector, antisymmetry eliminates the torsion-free affine connection from $\mathcal B_{\mu\nu}=D_\mu B_\nu-D_\nu B_\mu$.

Expanding the inverse metric and the volume element to first order in $\kappa$ gives
\begin{align}
 \sqrt{-g}\,g^{\mu\nu}&=\eta^{\mu\nu}+\kappa P_h^{\mu\nu}+O(\kappa^2),\nonumber\\
 P_h^{\mu\nu}&=\tfrac12h\eta^{\mu\nu}-h^{\mu\nu},\nonumber\\
 \sqrt{-g}\,g^{\mu\rho}g^{\nu\sigma}
 &=\eta^{\mu\rho}\eta^{\nu\sigma}+\kappa C_h^{\mu\nu\rho\sigma}+O(\kappa^2),\nonumber\\
 C_h^{\mu\nu\rho\sigma}&=P_h^{\mu\rho}\eta^{\nu\sigma}-\eta^{\mu\rho}h^{\nu\sigma}.
 \label{eq:metric-vertex-expansion}
\end{align}
The term $-\kappa C_h^{\mu\nu\rho\sigma}F_{\mu\nu}F_{\rho\sigma}/4$ in the electromagnetic action generates the $g\gamma\gamma$ vertex. With the scalar current $j_0^\nu=-i\phi^*\overleftrightarrow{\partial^\nu}\phi$, the two scalar interactions linear in the graviton that contribute to elastic conversion are
\begin{align}
 \mathcal L_{h,0}^{\rm dens}={}&-\kappa P_h^{\mu\nu}(\partial_\mu\phi)^*\partial_\nu\phi
 -\tfrac12\kappa h m_X^2|\phi|^2,\nonumber\\
 \mathcal L_{hA,0}^{\rm dens}={}&-\kappa e_X P_h^{\mu\nu}A_\mu j_{0,\nu}.
 \label{eq:scalar-vertex-action}
\end{align}
The scalar action at $A_\mu=0$ generates the $XXg$ vertex. The metric dependence of the current coupling $-e_X A_\mu j_0^\mu$ generates the $XXg\gamma$ contact interaction. Between scalar states the derivative in $j_0^\nu$ gives $(p+p')^\nu$, so a single insertion of this interaction contributes $-i\kappa e_X P_H^{\mu\nu}\epsilon_{\gamma,\mu}^*(p+p')_\nu$ for an incoming graviton of polarization $H_{\mu\nu}$ and an outgoing photon. The trace term in $P_H$ vanishes for a transverse-traceless polarization.

For the Dirac field, the symmetric tetrad gives $\sqrt{-g}\,e_a{}^\mu=\delta_a{}^\mu+\kappa(h\delta_a{}^\mu-h_a{}^\mu)/2+O(\kappa^2)$. The same expansion multiplies the derivative bilinear and the electromagnetic current, yielding
\begin{align}
 \mathcal L_{h,1/2}^{\rm dens}={}&\tfrac12\kappa h\mathcal L_{1/2}^{\rm flat}
 -\frac{i\kappa}{4}h_{\mu\nu}\bar\psi\gamma^\mu
 \overleftrightarrow{\partial^\nu}\psi ,\nonumber\\
 \mathcal L_{hA,1/2}^{\rm dens}={}&\frac{\kappa e_X}{2}
 (h_a{}^\mu-h\delta_a{}^\mu)A_\mu\bar\psi\gamma^a\psi .
 \label{eq:dirac-vertex-action}
\end{align}
Here $\mathcal L_{1/2}^{\rm flat}$ is the flat-space Dirac density at $A_\mu=0$. For a symmetric tetrad without torsion, the spin connection makes no contribution at linear order. The two-sided derivative gives the sum of the incoming and outgoing fermion momenta even when one fermion leg is off shell.

For a charged vector, $\mathcal B=b+i e_X c$, with $b_{\mu\nu}=\partial_\mu B_\nu-\partial_\nu B_\mu$ and $c_{\mu\nu}=A_\mu B_\nu-A_\nu B_\mu$. The $XXg$ interaction contains the contraction of $b^*b$ with $-\kappa C_h^{\mu\nu\rho\sigma}/2$ and the mass term $-\kappa m_X^2 P_h^{\mu\nu}B_\mu^*B_\nu$. In $\mathcal B_{\mu\nu}^*\mathcal B_{\rho\sigma}$, the term linear in the photon field is $i e_X(b_{\mu\nu}^*c_{\rho\sigma}-c_{\mu\nu}^*b_{\rho\sigma})$. Its contraction with $-\kappa C_h^{\mu\nu\rho\sigma}/2$ gives the kinetic contribution to the contact interaction. The field-strength coupling in Eq.~\eqref{eq:matter-actions} adds $i\kappa e_X C_h^{\mu\nu\rho\sigma}F_{\mu\nu}B_\rho^*B_\sigma$.

The two orderings of the three-point vertices on the target line give intermediate momenta $p+k$ and $p-k'$ in the $s$ and $u$ channels, respectively. The exchanged photon in the $t$ channel carries $q^\mu=k^\mu-k'^\mu$. The contact vertex completes the sum required by the electromagnetic and gravitational Ward identities. The common form factor in Eq.~\eqref{eq:tree-sum} multiplies the diagonal and interference terms in the cross section by the same factor $|F_{\rm atom}(q^2)|^2$.

\subsection{Spin dependence and the low-energy limit}

The elementary on-shell graviton photoproduction amplitude factorizes into the electromagnetic Compton amplitude and a common factor $\mathcal H$~\cite{Holstein:2006bh,Bjerrum-Bohr:2014lea}. One polarization vector in the graviton helicity tensor enters the Compton amplitude and the other enters $\mathcal H$. The squared modulus in the laboratory frame is the same for both helicities,
\begin{equation}
 |\mathcal H|^2=\frac{G_Nm_X^2}{\alpha Z^2}
                   \cot^2\frac{\theta}{2}.
 \label{eq:factorized-prefactor}
\end{equation}
The target spin enters through the unpolarized Compton cross section $\dd\sigma_{\rm C}/\dd t=4\pi\alpha^2 Z^4\mathcal C_S/(s-m_X^2)^2$, with
\begin{align}
 \mathcal C_0 &= 1-\tfrac12\sin^2\theta,\nonumber\\
 \mathcal C_{1/2}&=\mathcal C_0+\frac{T_X}{m_X}\sin^2\frac{\theta}{2},\nonumber\\
 \mathcal C_1&=\mathcal C_0+\frac{8T_X}{3m_X}\sin^2\frac{\theta}{2}
       \left(1+\frac{T_X}{m_X}\sin^2\frac{\theta}{2}\right).
 \label{eq:compton-polynomials}
\end{align}
Here $\mathcal C_{1/2}=(E_g/E_\gamma+E_\gamma/E_g-\sin^2\theta)/2$ is the Klein--Nishina factor. Multiplication by $|\mathcal H|^2$ changes the charge dependence from $Z^4$ to $Z^2$. Substitution into Eq.~\eqref{eq:integrated-spin-kernels} and the Jacobian $|\dd t/\dd\Omega|=E_\gamma^2/\pi$ give Eq.~\eqref{eq:finite}.

The relative sizes of individual diagrams depend on the gauge. In the target rest frame the graviton is in transverse-traceless gauge ($H_{0\mu}=0$) and the photon in radiation gauge ($\epsilon_\gamma^0=k'\cdot\epsilon_\gamma=0$). For $E_g\ll m_X$ at fixed $0<q^2/q_{\max}^2<1$, the leading point-target charge matrix element is $2e_Xm_X$ and is diagonal in spin. Up to an overall phase, the point-target amplitude for photon exchange is
\begin{equation}
 \mathcal M_t=
 2\kappa e_Xm_X\frac{E_\gamma H^{ij}q_i\epsilon_{\gamma j}^*}{q^2}
 \,\mathbf 1_{\rm spin}+O(\kappa e_X E_g).
 \label{eq:charge-amplitude}
\end{equation}
The leading term is $O(\kappa e_Xm_X)$ at fixed $q^2/q_{\max}^2$. In the forward limit $H^{ij}q_i$ supplies one power of $q$, leaving a $1/q$ dependence in the point-target amplitude. For $\mu\ll q\ll\min(R_{\rm ch}^{-1},q_{\max})$, Eq.~\eqref{eq:transfer-exact} reduces to $\dd\sigma_S/\dd q^2\simeq4\pi G_N\alpha Z^2/q^2$. At $q\ll\mu$, charge neutrality instead gives $F_{\rm atom}(q^2)=O(q^2)$ and the differential cross section vanishes as $q^2$.

For scalar and Dirac targets the $s$ channel vanishes by $H_{\mu\nu}(2p+k)^\nu=0$. The scalar $u$ channel vanishes by $(2p-k')\cdot\epsilon_\gamma^*=0$. In the Dirac $u$ channel, the $m_X(1+\gamma^0)$ part of the propagator numerator vanishes because $\gamma^0u(p)=u(p)$ implies
\[
 (1+\gamma^0)\gamma^i\epsilon_{\gamma i}^*u(p)=0 .
\]
The remaining numerator and the graviton vertex each supply a power of $E_\gamma$. With $u-m_X^2=-2m_XE_\gamma$, this gives $\mathcal M_u=O(\kappa e_X E_g)$. The scalar and Dirac contact terms couple to spatial currents of order $E_g$ and have the same scaling.

For a vector target the kinetic and mass terms in the graviton vertex cancel at order $m_X^2$, leaving $O(\kappa m_X E_g)$. For a spatial internal index the Proca propagator scales as $1/(m_X E_g)$ and the photon vertex as $e_X E_g$. A temporal index gives $1/m_X^2$ and at most $e_Xm_X$, respectively. Both target-exchange amplitudes are therefore $O(\kappa e_X E_g)$. In the contact term, $b_{i0}=O(m_X)$ multiplies $c_{j0}=O(E_g/m_X)$, while $b_{ij}$ and $F_{\mu\nu}$ are $O(E_g)$. The contact amplitude is therefore also $O(\kappa e_X E_g)$. For all three spins, photon exchange thus gives the entire leading low-energy amplitude in these gauges.

In the static limit, $|\mathbf q|^2=q^2+T_X^2\simeq q^2$. Restoring the atomic charge form factor gives the electrostatic potential in momentum space, $|\bar A^0(\mathbf q)|^2=|ZeF_{\rm atom}(q^2)|^2/|\mathbf q|^4$. Splitting the field strength into the static target field $\bar F_{\mu\nu}$ and the outgoing wave $f_{\mu\nu}$ gives the mixed term
\begin{equation}
 \mathcal L_{\rm mix}=\kappa h^{ij}\bar F_{i\nu} f_j{}^\nu
 =-\kappa h^{ij}\bar E_i E^{(\gamma)}_j .
 \label{eq:static-field-coupling}
\end{equation}
For a unit-normalized helicity tensor, the average of $|H^{ij}q_i\epsilon_{\gamma j}^*|^2$ over graviton helicities, summed over photon polarizations, is $E_g^2\sin^2\theta(1+\cos^2\theta)/4$ in the static limit. With $|\mathbf q|=2E_g\sin(\theta/2)$, Eq.~\eqref{eq:static-field-coupling} gives $\dd\sigma/\dd\Omega=G_N\alpha Z^2 K(\theta)|F_{\rm atom}(q^2)|^2$, the integrand of Eq.~\eqref{eq:sigma}.

\subsection{Energy dependence of the total cross section}
\label{app:asymptotic-cross-section}

The three limits in Eq.~\eqref{eq:charge-limits} follow from the hierarchy $\mu\ll R_{\rm ch}^{-1}\ll m_X$. For $2E_g\ll R_{\rm ch}^{-1}$ the nucleus remains unresolved over the full kinematic range. Setting $F_N\simeq1$ and $q_{\max}\simeq2E_g$ in Eq.~\eqref{eq:transfer-exact} gives
\begin{equation}
 \begin{aligned}
 \frac{\sigma_S}{4\pi G_N\alpha Z^2}
 &\simeq\int_0^{4E_g^2}\frac{q^2\,\dd q^2}{(q^2+\mu^2)^2}\\[-2pt]
 &\quad\times\left(1-\frac{q^2}{4E_g^2}\right)
 \frac{1+\cos^2\theta}{2}.
 \end{aligned}
 \label{eq:charge-integral}
\end{equation}
Since $\cos\theta\simeq1-q^2/(2E_g^2)$, the product of the two factors on the second line is a cubic polynomial in $q^2/(4E_g^2)$ with coefficients $1,-3,4,-2$ in ascending powers. For $2E_g\ll\mu$, the denominator in the integrand reduces to $\mu^4$. The four terms then contribute $1/2$, $-1$, $1$, and $-2/5$ to the coefficient of $(2E_g/\mu)^4$. Their sum gives the factor $1/10$ in Eq.~\eqref{eq:charge-limits}. For $\mu\ll2E_g\ll R_{\rm ch}^{-1}$, only the constant term in the polynomial contributes a logarithm,
\begin{equation}
 \int_0^{4E_g^2}\frac{q^2\,\dd q^2}{(q^2+\mu^2)^2}
 \simeq \ln\frac{4E_g^2}{\mu^2}-1 .
 \label{eq:screening-logarithm}
\end{equation}
The other three terms remain integrable at $\mu=0$ and contribute $-3+4/2-2/3=-5/3$. Adding the $-1$ from Eq.~\eqref{eq:screening-logarithm} gives the constant $-8/3$ in the second line of Eq.~\eqref{eq:charge-limits}.

For $2E_g\gg R_{\rm ch}^{-1}$, the nuclear form factor limits the dominant transfers to $q\lesssim R_{\rm ch}^{-1}\ll q_{\max}$. Both kinematic factors in Eq.~\eqref{eq:transfer-exact} then approach unity, even for $E_g\gtrsim m_X$. Extending the upper integration limit to infinity gives
\begin{equation}
 \frac{\sigma_S}{4\pi G_N\alpha Z^2}
 \simeq\int_0^\infty\frac{\dd q^2}{q^2}
 |F_{\rm atom}(q^2)|^2 .
 \label{eq:coherent-plateau}
\end{equation}
Expanding the square in Eq.~\eqref{eq:screen} gives $|F_{\rm atom}|^2=(F_N^2-F_e)-F_e(1-F_e)+2F_e(1-F_N)$. The last term is small because $F_N$ is close to unity wherever $F_e$ is appreciable. Its integral is of order $(\mu R_{\rm ch})^2\ln[1/(\mu R_{\rm ch})]$. The two remaining integrals are
\begin{align}
 \int_0^\infty\frac{\dd q^2}{q^2}(F_N^2-F_e)
 &=\ln\frac{3}{\mu^2R_{\rm ch}^2}-\gamma_{\rm E},\nonumber\\
 \int_0^\infty\frac{\dd q^2}{q^2}F_e(1-F_e)
 &=\int_0^\infty\frac{\mu^2\,\dd q^2}{(q^2+\mu^2)^2}=1.
 \label{eq:plateau-contributions}
\end{align}
In the first line, the logarithms at the lower integration limit cancel between the Gaussian and electron terms. The finite part of the exponential integral supplies $-\gamma_{\rm E}$. Subtracting the second line gives the saturation value in Eq.~\eqref{eq:charge-limits}.

\section{Target recoil and the photon energy spectrum}
\label{app:photon-moments}

For elastic conversion on a stationary target, $E_\gamma=E_g-q^2/(2m_X)$. The photon spectrum entering Eq.~\eqref{eq:photon-spectrum} is therefore
\begin{equation}
 \frac{\dd\sigma_X}{\dd E_\gamma}
 =2m_X\left.\frac{\dd\sigma_X}{\dd q^2}\right|_{q^2=2m_X(E_g-E_\gamma)} ,
 \label{eq:recoil-photon-jacobian}
\end{equation}
with support on $E_g-T_{\max}\leq E_\gamma\leq E_g$, where $T_{\max}=q_{\max}^2/(2m_X)=2E_g^2/(m_X+2E_g)$. For the spin-zero targets $^{12}\mathrm C$ and $^{16}\mathrm O$, Eq.~\eqref{eq:transfer-exact} is exact within the charge approximation. The factor $E_\gamma^2$ in Eq.~\eqref{eq:finite} cancels against the Jacobian $|\dd\Omega/\dd q^2|=\pi/E_\gamma^2$, giving
\begin{equation}
 \frac{\dd\sigma_0}{\dd q^2}
 =\frac{\pi G_N\alpha Z^2}{E_g^2}\,
 K(\theta)\,|F_{\rm atom}(q^2)|^2 ,
 \label{eq:scalar-transfer-distribution}
\end{equation}
where $\cos\theta=1-q^2/(2E_gE_\gamma)$. The same nuclear and electronic form factors in Eq.~\eqref{eq:screen} enter both the total cross section and the recoil moments,
\begin{equation}
 \langle T_X^n\rangle=
 \frac{1}{\sigma_0}\int_0^{q_{\max}^2}
 \left(\frac{q^2}{2m_X}\right)^n
 \frac{\dd\sigma_0}{\dd q^2}\,\dd q^2 .
 \label{eq:recoil-moments}
\end{equation}
At fixed $E_g$, the photon spectrum before selection has mean $E_g-\langle T_X\rangle$ and variance $\langle T_X^2\rangle-\langle T_X\rangle^2$.

For oxygen at $E_g=78$~MeV, restricting the integral in Eq.~\eqref{eq:recoil-moments} with $n=0$ to $q<10$~MeV gives $79.1\%$ of the cross section. These events have $T_X<3.36$~keV. Although the recoil spectrum extends to $808$~keV, its mean and standard deviation are only $11.1$ and $43.4$~keV, respectively. The latter is less than $1\%$ of the SK-IV energy resolution of $6.34$~MeV. For carbon at $E_g=6.8$~MeV, the corresponding mean and standard deviation are $0.226$ and $0.713$~keV, respectively, compared with a Borexino response width of $0.37$~MeV. Detector resolution thus dominates the observed width in both samples. Since the selection probability depends on photon energy, the Borexino and SK-IV predictions retain the full spectrum in Eq.~\eqref{eq:recoil-photon-jacobian} and use $E_{\rm vis}=E_\gamma$ in Eq.~\eqref{eq:detected-rate}, neglecting light from the recoiling nucleus.

For natural xenon, $T_{\max}=16.4$~eV at $E_g=1$~MeV, the upper end of the xenon analysis. This is small compared with the $1$~keV reconstructed bin width. The xenon calculation sets $E_{\rm vis}=E_g$ for fully contained events and uses Eq.~\eqref{eq:sigma} with the momentum transfer evaluated from the exact two-body kinematics. At $1$~MeV the resulting cross section exceeds the scalar result of Eq.~\eqref{eq:finite} by a relative amount of $1.6\times10^{-6}$.

\section{A Simple Scaling Estimate of the \texorpdfstring{$h_{\mathrm{c}}$}{hc} Sensitivity}
\label{app:cast-xenon-estimate}

In CAST, the conversion amplitude builds up coherently along the magnet bore. For a uniform transverse field $B_\perp$ over a coherent length $L$, the weak-mixing probability in SI units is~\cite{Ejlli:2019bqj}
\begin{equation}
 P\simeq\frac{4\pi G_N}{\mu_0c^4}(B_\perp L)^2
 =8.3\times10^{-38}
 \left(\frac{B_\perp L}{\mathrm{T\,m}}\right)^2 .
 \label{eq:cast-xenon-mixing}
\end{equation}
The CAST magnet has $B_\perp\simeq9\,\mathrm{T}$ and $L\simeq9.3\,\mathrm{m}$, giving $P_{\rm CAST}\simeq5.8\times10^{-34}$~\cite{CAST:2017uph,Ejlli:2019bqj}.

In liquid xenon, conversion probabilities add over individual atoms when the momentum transfer resolves their separation. The electric field of an elementary charge at one Bohr radius $a_0$ is $E\simeq5.1\times10^{11}\,\mathrm{V\,m^{-1}}$. Substituting $B_\perp\sim E/c\simeq1.7\times10^3\,\mathrm{T}$ and $L\sim a_0$ in Eq.~\eqref{eq:cast-xenon-mixing} gives a probability $P_1\sim6.8\times10^{-52}$ per encounter with a unit charge.

The xenon density $\rho_{\rm Xe}\simeq2.86\times10^3\,\mathrm{kg\,m^{-3}}$ and atomic mass $m_{\rm Xe}\simeq2.18\times10^{-25}\,\mathrm{kg}$ give $n_{\rm Xe}=\rho_{\rm Xe}/m_{\rm Xe}\simeq1.31\times10^{28}\,\mathrm{m^{-3}}$. In the XENONnT SR0 and SR1b sample, the fiducial mass averaged over live time is $M_{\rm fid}=4.19\,\mathrm{t}$ out of an active mass $M_{\rm act}=5.9\,\mathrm{t}$~\cite{XENON:2022ltv,XENON:2026rbz}. Averaged over the active volume, the density of fiducial atoms is thus $(n_{\rm Xe})_{\rm fid}\simeq0.71\,n_{\rm Xe}\simeq9.32\times10^{27}\,\mathrm{m^{-3}}$. A path of length $\ell\simeq1.49\,\mathrm{m}$ along the chamber axis samples a mean column density $(n_{\rm Xe}\ell)_{\rm fid}\simeq1.39\times10^{28}\,\mathrm{m^{-2}}$. The corresponding number of encounters within one Bohr radius is $N_{\rm enc}\sim\pi a_0^2(n_{\rm Xe}\ell)_{\rm fid}\simeq1.22\times10^8$. For $q\ll\mu$ and $\mu R_{\rm ch}\ll1$, charge neutrality gives $F_{\rm atom}(q^2)\simeq(q/\mu)^2$ in Eq.~\eqref{eq:screen}. Taking $q\sim5\,\mathrm{keV}$ and a representative screening scale $\mu\sim20\,\mathrm{keV}$ gives $F_{\rm atom}\sim0.063$. For xenon ($Z=54$), the probability per transit is then
\begin{equation}
 P_{\rm XENONnT}^{\rm rough}
 \sim N_{\rm enc}\,P_1 Z^2 |F_{\rm atom}|^2
 \sim 9.46\times10^{-43}.
 \label{eq:cast-xenon-atomic}
\end{equation}
This estimate depends on the chosen encounter radius and momentum transfer. Integrating over momentum transfer instead gives $P_{\rm XENONnT}\simeq \sigma_{\rm Xe}M_{\rm fid}/(m_{\rm Xe}A)\simeq1.11\times10^{-41}$ at $E_g=5.5\,\mathrm{keV}$, where $\sigma_{\rm Xe}$ follows from Eq.~\eqref{eq:sigma} and $A$ is the full transverse area of the chamber. The product $P_{\rm XENONnT}A$ depends only on the cross section and the number of fiducial atoms.

For approximately constant $h_c$ across a bandwidth $\Delta f$ and unit detection and selection efficiencies, the signal rate scales as $S/t\propto h_c^2PA\Delta f$, where $A$ is the collection area and $t$ the live time. The observed count $N_{\rm obs}$ sets the scale of the upper limit $S^{\rm lim}$ on the signal,
\begin{equation}
 W=\frac{N_{\rm obs}}{t},
 \qquad \frac{S^{\rm lim}}{t}\sim W.
 \label{eq:cast-xenon-observed-rate}
\end{equation}
The corresponding strain limits obey
\begin{equation}
 \frac{h_{c,\rm XENONnT}^{\rm lim}}{h_{c,\rm CAST}^{\rm lim}}
 \simeq
 \sqrt{\frac{W_{\rm XENONnT}}{W_{\rm CAST}}
       \frac{(PA\Delta f)_{\rm CAST}}{(PA\Delta f)_{\rm XENONnT}}} .
 \label{eq:cast-xenon-strain-ratio}
\end{equation}
For CAST, the collection area includes both bores, and the rate and nominal bandwidth follow the X-ray reanalysis~\cite{CAST:2017uph,Ejlli:2019bqj}. XENONnT recorded 32 events at 5--6~keV in 214.3 live days~\cite{XENON:2026rbz}. The XENONnT entry below uses the integrated cross section.

\par\smallskip\noindent
{\small
\begin{tabular*}{\columnwidth}{@{\extracolsep{\fill}}lcc@{}}
 \hline
 Quantity & CAST & XENONnT \\
 \hline
 Observed rate $W$ ($\mathrm{s^{-1}}$) & $1.5\times10^{-4}$ & $1.73\times10^{-6}$ \\
 Single-pass probability $P$ & $5.8\times10^{-34}$ & $1.11\times10^{-41}$ \\
 Geometric area $A$ ($\mathrm{m^2}$) & $2.90\times10^{-3}$ & $1.39$ \\
 Bandwidth $\Delta f$ ($\mathrm{Hz}$) & $10^{18}$ & $2.42\times10^{17}$ \\
 $PA\Delta f$ ($\mathrm{m^2\,Hz}$) & $1.7\times10^{-18}$ & $3.74\times10^{-24}$ \\
 \hline
\end{tabular*}}\par\smallskip

With the integrated probability for xenon, Eq.~\eqref{eq:cast-xenon-strain-ratio} gives
\begin{equation}
 \frac{h_{c,\rm XENONnT}^{\rm lim}}{h_{c,\rm CAST}^{\rm lim}}
 \simeq 72.
 \label{eq:cast-xenon-numerical-ratio}
\end{equation}
At the bin center, $E_g=5.5\,\mathrm{keV}$, the ratio of the curves in Fig.~\ref{fig:detector-limits} is about $49.2$ in this work. The numerator is the upper endpoint of the nominal 95\% XENONnT profile-likelihood interval for the 5--6~keV bin. The denominator is the published CAST 95\% limit with its original bandwidth and angular acceptance.

\bibliographystyle{JHEP}
\bibliography{refe_API}

@article{LIGOScientific:2016aoc,
    author = "Abbott, B. P. and others",
    collaboration = "LIGO Scientific, Virgo",
    title = "{Observation of Gravitational Waves from a Binary Black Hole Merger}",
    eprint = "1602.03837",
    archivePrefix = "arXiv",
    primaryClass = "gr-qc",
    reportNumber = "LIGO-P150914",
    doi = "10.1103/PhysRevLett.116.061102",
    journal = "Phys. Rev. Lett.",
    volume = "116",
    number = "6",
    pages = "061102",
    year = "2016"
}

@article{Campbell:2023qbf,
    author = "Campbell, William M. and Goryachev, Maxim and Tobar, Michael E.",
    title = "{The multi-mode acoustic gravitational wave experiment: MAGE}",
    eprint = "2307.00715",
    archivePrefix = "arXiv",
    primaryClass = "gr-qc",
    doi = "10.1038/s41598-023-35670-y",
    journal = "Sci. Rep.",
    volume = "13",
    number = "1",
    pages = "10638",
    year = "2023"
}

@article{Ejlli:2019bqj,
    author = "Ejlli, Aldo and Ejlli, Damian and Cruise, Adrian Mike and Pisano, Giampaolo and Grote, Hartmut",
    title = "{Upper limits on the amplitude of ultra-high-frequency gravitational waves from graviton to photon conversion}",
    eprint = "1908.00232",
    archivePrefix = "arXiv",
    primaryClass = "gr-qc",
    doi = "10.1140/epjc/s10052-019-7542-5",
    journal = "Eur. Phys. J. C",
    volume = "79",
    number = "12",
    pages = "1032",
    year = "2019"
}

@article{He:2023xoh,
    author = "He, Yutong and Giri, Sambit K. and Sharma, Ramkishor and Mtchedlidze, Salome and Georgiev, Ivelin",
    title = "{Inverse Gertsenshtein effect as a probe of high-frequency gravitational waves}",
    eprint = "2312.17636",
    archivePrefix = "arXiv",
    primaryClass = "astro-ph.CO",
    reportNumber = "NORDITA-2023-066",
    doi = "10.1088/1475-7516/2024/05/051",
    journal = "JCAP",
    volume = "05",
    pages = "051",
    year = "2024"
}

@article{Tian:2026jqy,
    author = "Tian, Hongliang and Wu, Lei and Yang, Xiaolong and Yuan, Qiang and Zhu, Bin",
    title = "{Search for High-Frequency Gravitational Waves via Geomagnetic Conversion with Radio Telescopes}",
    eprint = "2606.13642",
    archivePrefix = "arXiv",
    primaryClass = "gr-qc",
    month = "6",
    year = "2026"
}

@article{Figueroa:2026xwl,
    author = "Figueroa, Pablo and Garc{\'\i}a-Cely, Camilo and Landini, Giacomo",
    title = "{Dark Matter Direct-Detection Experiments as Gravitational-Wave Telescopes at X-Ray Frequencies}",
    eprint = "2612.15478",
    archivePrefix = "arXiv",
    primaryClass = "hep-ph",
    month = "12",
    year = "2026"
}

@article{Holstein:2006bh,
    author = "Holstein, Barry R.",
    title = "{Graviton Physics}",
    eprint = "gr-qc/0607045",
    archivePrefix = "arXiv",
    doi = "10.1119/1.2338547",
    journal = "Am. J. Phys.",
    volume = "74",
    pages = "1002--1011",
    year = "2006"
}

@article{Bjerrum-Bohr:2014lea,
    author = "Bjerrum-Bohr, N. E. J. and Holstein, Barry R. and Plant{\'e}, Ludovic and Vanhove, Pierre",
    title = "{Graviton-Photon Scattering}",
    eprint = "1410.4148",
    archivePrefix = "arXiv",
    primaryClass = "gr-qc",
    reportNumber = "IPHT-T14-148, IHES-P-14-32",
    doi = "10.1103/PhysRevD.91.064008",
    journal = "Phys. Rev. D",
    volume = "91",
    number = "6",
    pages = "064008",
    year = "2015"
}

@article{Tsai:1973py,
    author = "Tsai, Yung-Su",
    title = "{Pair Production and Bremsstrahlung of Charged Leptons}",
    reportNumber = "SLAC-PUB-1365",
    doi = "10.1103/RevModPhys.46.815",
    journal = "Rev. Mod. Phys.",
    volume = "46",
    pages = "815",
    year = "1974",
    note = "[Erratum: Rev.Mod.Phys. 49, 421--423 (1977)]"
}

@article{XENON:2022ltv,
    author = "Aprile, E. and others",
    collaboration = "XENON",
    title = "{Search for New Physics in Electronic Recoil Data from XENONnT}",
    eprint = "2207.11330",
    archivePrefix = "arXiv",
    primaryClass = "hep-ex",
    doi = "10.1103/PhysRevLett.129.161805",
    journal = "Phys. Rev. Lett.",
    volume = "129",
    number = "16",
    pages = "161805",
    year = "2022"
}

@article{PandaX:2024cic,
    author = "Zeng, Xinning and others",
    collaboration = "PandaX",
    title = "{Exploring New Physics with PandaX-4T Low Energy Electronic Recoil Data}",
    eprint = "2408.07641",
    archivePrefix = "arXiv",
    primaryClass = "hep-ex",
    doi = "10.1103/PhysRevLett.134.041001",
    journal = "Phys. Rev. Lett.",
    volume = "134",
    number = "4",
    pages = "041001",
    year = "2025"
}

@article{XENON:2024mlv,
    author = "Aprile, E. and others",
    collaboration = "XENON",
    title = "{XENONnT analysis: Signal reconstruction, calibration, and event selection}",
    eprint = "2409.08778",
    archivePrefix = "arXiv",
    primaryClass = "hep-ex",
    doi = "10.1103/PhysRevD.111.062006",
    journal = "Phys. Rev. D",
    volume = "111",
    number = "6",
    pages = "062006",
    year = "2025"
}

@article{XENON:2026rbz,
    author = "Aprile, E. and others",
    collaboration = "XENON",
    title = "{First Measurement of Solar Neutrinos through Elastic Neutrino-Electron Scattering at the keV Scale}",
    eprint = "2608.29450",
    archivePrefix = "arXiv",
    primaryClass = "hep-ex",
    month = "8",
    year = "2026"
}

@article{PandaX:2026rug,
    author = "Li, Zhiyuan and others",
    collaboration = "PandaX",
    title = "{Search for neutrinoless quadruple beta decay of $^{136}$Xe in PandaX-4T detector}",
    eprint = "2609.10048",
    archivePrefix = "arXiv",
    primaryClass = "nucl-ex",
    month = "9",
    year = "2026"
}

@article{PandaX-4T:2024fls,
    author = "Bo, Zihao and others",
    collaboration = "PandaX-4T, PandaX",
    title = "{Measurement of two-neutrino double electron capture half-life of $^{124}$Xe with PandaX-4T}",
    eprint = "2411.14355",
    archivePrefix = "arXiv",
    primaryClass = "nucl-ex",
    doi = "10.1007/JHEP05(2025)119",
    journal = "JHEP",
    volume = "05",
    pages = "119",
    year = "2025"
}

@article{LZ:2025zpw,
    author = "Akerib, D. S. and others",
    collaboration = "LZ",
    title = "{Search for New Physics via Low-Energy Electron Recoils with a 4.2 Tonne-Year Exposure from the LZ Experiment}",
    eprint = "2511.17350",
    archivePrefix = "arXiv",
    primaryClass = "hep-ex",
    doi = "10.1103/wnxl-yf95",
    journal = "Phys. Rev. Lett.",
    volume = "137",
    number = "10",
    pages = "101803",
    year = "2026"
}

@dataset{LZData2026,
  author = {{LZ Collaboration}},
  title  = {Data for Search for New Physics via Low-Energy Electron Recoils with a 4.2 Tonne-Year Exposure from the {LZ} Experiment},
  year   = {2026},
  doi    = {10.17182/hepdata.181350.v1},
  note   = {{HEPData} 181350, version~1}
}

@article{PandaX:2026qdp,
    author = "Chen, Peiyuan and others",
    collaboration = "PandaX",
    title = "{A First Indication of Low-Energy Solar Neutrino-Electron Scattering with PandaX-4T Run 2 Data}",
    eprint = "2607.02405",
    archivePrefix = "arXiv",
    primaryClass = "hep-ex",
    month = "7",
    year = "2026"
}

@article{BOREXINO:2025dbp,
    author = "Basilico, D. and others",
    collaboration = "BOREXINO",
    title = "{Search for high energy 5.5 MeV solar axions with the complete Borexino dataset}",
    eprint = "2504.19135",
    archivePrefix = "arXiv",
    primaryClass = "hep-ex",
    doi = "10.1140/epjc/s10052-025-14811-9",
    journal = "Eur. Phys. J. C",
    volume = "85",
    number = "10",
    pages = "1182",
    year = "2025"
}

@article{Super-Kamiokande:2021jaq,
    author = "Abe, K. and others",
    collaboration = "Super-Kamiokande",
    title = "{Diffuse supernova neutrino background search at Super-Kamiokande}",
    eprint = "2109.11174",
    archivePrefix = "arXiv",
    primaryClass = "astro-ph.HE",
    doi = "10.1103/PhysRevD.104.122002",
    journal = "Phys. Rev. D",
    volume = "104",
    number = "12",
    pages = "122002",
    year = "2021"
}

@article{IceCube:2020wum,
    author = "Abbasi, R. and others",
    collaboration = "IceCube",
    title = "{The IceCube high-energy starting event sample: Description and flux characterization with 7.5 years of data}",
    eprint = "2011.03545",
    archivePrefix = "arXiv",
    primaryClass = "astro-ph.HE",
    doi = "10.1103/PhysRevD.104.022002",
    journal = "Phys. Rev. D",
    volume = "104",
    pages = "022002",
    year = "2021"
}

@article{Angeli:2013epw,
    author = "Angeli, I. and Marinova, K. P.",
    title = "{Table of experimental nuclear ground state charge radii: An update}",
    doi = "10.1016/j.adt.2011.12.006",
    journal = "Atom. Data Nucl. Data Tabl.",
    volume = "99",
    number = "1",
    pages = "69--95",
    year = "2013"
}

@article{Borexino:2017uhp,
    author = "Agostini, M. and others",
    collaboration = "Borexino",
    title = "{Improved measurement of $^8$B solar neutrinos with $1.5  kt\cdot y$ of Borexino exposure}",
    eprint = "1709.00756",
    archivePrefix = "arXiv",
    primaryClass = "hep-ex",
    doi = "10.1103/PhysRevD.101.062001",
    journal = "Phys. Rev. D",
    volume = "101",
    number = "6",
    pages = "062001",
    year = "2020"
}

@article{Super-Kamiokande:2023jbt,
    author = "Abe, K. and others",
    collaboration = "Super-Kamiokande",
    title = "{Solar neutrino measurements using the full data period of Super-Kamiokande-IV}",
    eprint = "2312.12907",
    archivePrefix = "arXiv",
    primaryClass = "hep-ex",
    reportNumber = "FERMILAB-PUB-24-1045-PPD",
    doi = "10.1103/PhysRevD.109.092001",
    journal = "Phys. Rev. D",
    volume = "109",
    number = "9",
    pages = "092001",
    year = "2024"
}

@article{LIGOScientific:2017vwq,
    author = "Abbott, B. P. and others",
    collaboration = "LIGO Scientific, Virgo",
    title = "{GW170817: Observation of Gravitational Waves from a Binary Neutron Star Inspiral}",
    eprint = "1710.05832",
    archivePrefix = "arXiv",
    primaryClass = "gr-qc",
    reportNumber = "LIGO-P170817",
    doi = "10.1103/PhysRevLett.119.161101",
    journal = "Phys. Rev. Lett.",
    volume = "119",
    number = "16",
    pages = "161101",
    year = "2017"
}

@article{KAGRA:2021vkt,
    author = "Abbott, R. and others",
    collaboration = "KAGRA, VIRGO, LIGO Scientific",
    title = "{GWTC-3: Compact Binary Coalescences Observed by LIGO and Virgo during the Second Part of the Third Observing Run}",
    eprint = "2111.03606",
    archivePrefix = "arXiv",
    primaryClass = "gr-qc",
    reportNumber = "LIGO-P2000318",
    doi = "10.1103/PhysRevX.13.041039",
    journal = "Phys. Rev. X",
    volume = "13",
    number = "4",
    pages = "041039",
    year = "2023"
}

@article{NANOGrav:2023gor,
    author = "Agazie, Gabriella and others",
    collaboration = "NANOGrav",
    title = "{The NANOGrav 15 yr Data Set: Evidence for a Gravitational-wave Background}",
    eprint = "2306.16213",
    archivePrefix = "arXiv",
    primaryClass = "astro-ph.HE",
    doi = "10.3847/2041-8213/acdac6",
    journal = "Astrophys. J. Lett.",
    volume = "951",
    number = "1",
    pages = "L8",
    year = "2023"
}

@article{EPTA:2023fyk,
    author = "Antoniadis, J. and others",
    collaboration = "EPTA, InPTA",
    title = "{The second data release from the European Pulsar Timing Array - III. Search for gravitational wave signals}",
    eprint = "2306.16214",
    archivePrefix = "arXiv",
    primaryClass = "astro-ph.HE",
    doi = "10.1051/0004-6361/202346844",
    journal = "Astron. Astrophys.",
    volume = "678",
    pages = "A50",
    year = "2023"
}

@article{Anantua:2008am,
    author = "Anantua, Richard and Easther, Richard and Giblin, John T.",
    title = "{GUT-Scale Primordial Black Holes: Consequences and Constraints}",
    eprint = "0812.0825",
    archivePrefix = "arXiv",
    primaryClass = "astro-ph",
    doi = "10.1103/PhysRevLett.103.111303",
    journal = "Phys. Rev. Lett.",
    volume = "103",
    pages = "111303",
    year = "2009"
}

@article{Holometer:2016qoh,
    author = "Chou, Aaron S. and others",
    collaboration = "Holometer",
    title = "{MHz Gravitational Wave Constraints with Decameter Michelson Interferometers}",
    eprint = "1611.05560",
    archivePrefix = "arXiv",
    primaryClass = "astro-ph.IM",
    reportNumber = "FERMILAB-PUB-16-449-AE",
    doi = "10.1103/PhysRevD.95.063002",
    journal = "Phys. Rev. D",
    volume = "95",
    number = "6",
    pages = "063002",
    year = "2017"
}

@article{Goryachev:2021zzn,
    author = "Goryachev, Maxim and Campbell, William M. and Heng, Ik Siong and Galliou, Serge and Ivanov, Eugene N. and Tobar, Michael E.",
    title = "{Rare Events Detected with a Bulk Acoustic Wave High Frequency Gravitational Wave Antenna}",
    eprint = "2102.05859",
    archivePrefix = "arXiv",
    primaryClass = "gr-qc",
    doi = "10.1103/PhysRevLett.127.071102",
    journal = "Phys. Rev. Lett.",
    volume = "127",
    number = "7",
    pages = "071102",
    year = "2021"
}

@article{Gertsenshtein1962,
  author = {Gertsenshtein, M. E.},
  title = {Wave Resonance of Light and Gravitational Waves},
  journal = {Sov. Phys. JETP},
  volume = {14},
  pages = {84--85},
  year = {1962},
  url = {https://jetp.ras.ru/cgi-bin/e/index/e/14/1/p84?a=list}
}

@article{Boccaletti:1970pxw,
    author = "Boccaletti, D. and De Sabbata, V. and Fortini, P. and Gualdi, C.",
    title = "{Conversion of photons into gravitons and vice versa in a static electromagnetic field}",
    doi = "10.1007/BF02710177",
    journal = "Nuovo Cim. B",
    volume = "70",
    number = "2",
    pages = "129--146",
    year = "1970"
}

@article{CAST:2017uph,
    author = "Anastassopoulos, V. and others",
    collaboration = "CAST",
    title = "{New CAST Limit on the Axion-Photon Interaction}",
    eprint = "1705.02290",
    archivePrefix = "arXiv",
    primaryClass = "hep-ex",
    doi = "10.1038/nphys4109",
    journal = "Nature Phys.",
    volume = "13",
    pages = "584--590",
    year = "2017"
}

@article{Berlin:2021txa,
    author = {Berlin, Asher and Blas, Diego and Tito D'Agnolo, Raffaele and Ellis, Sebastian A. R. and Harnik, Roni and Kahn, Yonatan and Sch{\"u}tte-Engel, Jan},
    title = "{Detecting high-frequency gravitational waves with microwave cavities}",
    eprint = "2112.11465",
    archivePrefix = "arXiv",
    primaryClass = "hep-ph",
    reportNumber = "FERMILAB-PUB-21-724-SQMS-T",
    doi = "10.1103/PhysRevD.105.116011",
    journal = "Phys. Rev. D",
    volume = "105",
    number = "11",
    pages = "116011",
    year = "2022"
}

@article{Kim:2025izt,
    author = "Kim, Younggeun and others",
    title = "{Search for high-frequency gravitational waves via reanalysis of cavity axion data}",
    eprint = "2511.17817",
    archivePrefix = "arXiv",
    primaryClass = "hep-ex",
    doi = "10.1103/yqms-lznb",
    journal = "Phys. Rev. D",
    volume = "113",
    number = "7",
    pages = "072015",
    year = "2026"
}

@article{Tian:2026xeh,
    author = "Tian, Hongliang and Wu, Lei and Zhang, Yang and Zhu, Bin",
    title = "{Enhancing Graviton--Photon Conversion through Galactic Magnetic Turbulence}",
    eprint = "2611.15218",
    archivePrefix = "arXiv",
    primaryClass = "hep-ph",
    month = "11",
    year = "2026"
}

@article{Gupta:2026scx,
    author = "Gupta, Aman and Majumdar, Pratik and Roy, Sourov and Sarkar, Pratick",
    title = "{Constraints on high-frequency gravitational waves from graviton-photon conversion in the M87 galaxy}",
    eprint = "2604.01290",
    archivePrefix = "arXiv",
    primaryClass = "hep-ph",
    doi = "10.1103/hw1y-2m48",
    journal = "Phys. Rev. D",
    volume = "114",
    number = "4",
    pages = "043038",
    year = "2026"
}

@article{Donoghue:1994dn,
    author = "Donoghue, John F.",
    title = "{General relativity as an effective field theory: The leading quantum corrections}",
    eprint = "gr-qc/9405057",
    archivePrefix = "arXiv",
    reportNumber = "UMHEP-408",
    doi = "10.1103/PhysRevD.50.3874",
    journal = "Phys. Rev. D",
    volume = "50",
    pages = "3874--3888",
    year = "1994"
}

@article{DeLogi:1977qe,
    author = "De Logi, W. K. and Mickelson, A. R.",
    title = "{Electrogravitational Conversion Cross-Sections in Static Electromagnetic Fields}",
    doi = "10.1103/PhysRevD.16.2915",
    journal = "Phys. Rev. D",
    volume = "16",
    pages = "2915--2927",
    year = "1977"
}

@article{Choi:1994ax,
    author = "Choi, S. Y. and Shim, J. S. and Song, H. S.",
    title = "{Factorization and polarization in linearized gravity}",
    eprint = "hep-th/9411092",
    archivePrefix = "arXiv",
    reportNumber = "KEK-TH-415, HYUPT-94-10, SNUTP-94-03",
    doi = "10.1103/PhysRevD.51.2751",
    journal = "Phys. Rev. D",
    volume = "51",
    pages = "2751--2769",
    year = "1995"
}

@article{Voronov:1973kga,
    author = "Voronov, N. A.",
    title = "{Gravitational Compton effect and photoproduction of gravitons by electrons}",
    journal = "Sov. Phys. JETP",
    volume = "37",
    pages = "953--958",
    year = "1973"
}

@article{Abe:2020mcs,
    author = "Abe, Tomohiro and Hamaguchi, Koichi and Nagata, Natsumi",
    title = "{Atomic Form Factors and Inverse Primakoff Scattering of Axion}",
    eprint = "2012.02508",
    archivePrefix = "arXiv",
    primaryClass = "hep-ph",
    doi = "10.1016/j.physletb.2021.136174",
    journal = "Phys. Lett. B",
    volume = "815",
    pages = "136174",
    year = "2021"
}

@article{DeVries:1987atn,
    author = "De Vries, H. and De Jager, C. W. and De Vries, C.",
    title = "{Nuclear charge and magnetization density distribution parameters from elastic electron scattering}",
    doi = "10.1016/0092-640X(87)90013-1",
    journal = "Atom. Data Nucl. Data Tabl.",
    volume = "36",
    pages = "495--536",
    year = "1987"
}

@article{PandaX:2024med,
    author = "Luo, Yunyang and others",
    collaboration = "PandaX",
    title = "{Signal response model in PandaX-4T}",
    eprint = "2403.04239",
    archivePrefix = "arXiv",
    primaryClass = "physics.ins-det",
    doi = "10.1103/PhysRevD.110.023029",
    journal = "Phys. Rev. D",
    volume = "110",
    number = "2",
    pages = "023029",
    year = "2024"
}

@article{Borexino:2017mly,
    author = "Agostini, M. and others",
    collaboration = "Borexino",
    title = "{The Monte Carlo simulation of the Borexino detector}",
    eprint = "1704.02291",
    archivePrefix = "arXiv",
    primaryClass = "physics.ins-det",
    doi = "10.1016/j.astropartphys.2017.10.003",
    journal = "Astropart. Phys.",
    volume = "97",
    pages = "136--159",
    year = "2018"
}

@article{Dent:2020jhf,
    author = "Dent, James B. and Dutta, Bhaskar and Newstead, Jayden L. and Thompson, Adrian",
    title = "{Inverse Primakoff Scattering as a Probe of Solar Axions at Liquid Xenon Direct Detection Experiments}",
    eprint = "2006.15118",
    archivePrefix = "arXiv",
    primaryClass = "hep-ph",
    reportNumber = "MI-TH-2018",
    doi = "10.1103/PhysRevLett.125.131805",
    journal = "Phys. Rev. Lett.",
    volume = "125",
    number = "13",
    pages = "131805",
    year = "2020"
}

@article{Cui:2022owf,
    author = "Cui, Yanou and Kuo, Jui-Lin and Pradler, Josef and Tsai, Yu-Dai",
    title = "{Shining light on cosmogenic axions with neutrino experiments}",
    eprint = "2207.13107",
    archivePrefix = "arXiv",
    primaryClass = "hep-ph",
    reportNumber = "UCI-HEP-TR-2022-12, FERMILAB-PUB-22-883-T",
    doi = "10.1103/PhysRevD.106.115024",
    journal = "Phys. Rev. D",
    volume = "106",
    number = "11",
    pages = "115024",
    year = "2022"
}

@article{CDEX:2018lau,
    author = "Jiang, H. and others",
    collaboration = "CDEX",
    title = "{Limits on Light Weakly Interacting Massive Particles from the First 102.8 kg ${\times}$ day Data of the CDEX-10 Experiment}",
    eprint = "1802.09016",
    archivePrefix = "arXiv",
    primaryClass = "hep-ex",
    doi = "10.1103/PhysRevLett.120.241301",
    journal = "Phys. Rev. Lett.",
    volume = "120",
    number = "24",
    pages = "241301",
    year = "2018"
}

@article{IceCube:2012jwm,
    author = "Aartsen, M. G. and others",
    collaboration = "IceCube",
    title = "{Measurement of the Atmospheric $\nu_e$ flux in IceCube}",
    eprint = "1212.4760",
    archivePrefix = "arXiv",
    primaryClass = "hep-ex",
    doi = "10.1103/PhysRevLett.110.151105",
    journal = "Phys. Rev. Lett.",
    volume = "110",
    number = "15",
    pages = "151105",
    year = "2013"
}

@article{Aggarwal:2020olq,
    author = "Aggarwal, Nancy and others",
    title = "{Challenges and opportunities of gravitational-wave searches at MHz to GHz frequencies}",
    eprint = "2011.12414",
    archivePrefix = "arXiv",
    primaryClass = "gr-qc",
    reportNumber = "CERN-TH-2020-185, HIP-2020-28/TH, DESY 20-195, CERN-TH-2020-185, HIP-2020-28/TH, DESY 20-195",
    doi = "10.1007/s41114-021-00032-5",
    journal = "Living Rev. Rel.",
    volume = "24",
    number = "1",
    pages = "4",
    year = "2021"
}

@article{Belgacem:2024lzi,
    author = "Belgacem, Enis and Maggiore, Michele and Moreau, Thomas",
    title = "{Coupling elastic media to gravitational waves: an~effective field theory approach}",
    eprint = "2403.16550",
    archivePrefix = "arXiv",
    primaryClass = "gr-qc",
    doi = "10.1088/1475-7516/2024/07/028",
    journal = "JCAP",
    volume = "07",
    pages = "028",
    year = "2024"
}

@article{Tobar:2023ksi,
    author = "Tobar, Germain and Manikandan, Sreenath K. and Beitel, Thomas and Pikovski, Igor",
    title = "{Detecting single gravitons with quantum sensing}",
    eprint = "2308.15440",
    archivePrefix = "arXiv",
    primaryClass = "quant-ph",
    reportNumber = "NORDITA 2023-040",
    doi = "10.1038/s41467-024-51420-8",
    journal = "Nature Commun.",
    volume = "15",
    number = "1",
    pages = "7229",
    year = "2024"
}

@article{Kahn:2023mrj,
    author = {Kahn, Yonatan and Sch{\"u}tte-Engel, Jan and Trickle, Tanner},
    title = "{Searching for high-frequency gravitational waves with phonons}",
    eprint = "2311.17147",
    archivePrefix = "arXiv",
    primaryClass = "hep-ph",
    reportNumber = "FERMILAB-PUB-23-668-T, RIKEN-iTHEMS-Report-23",
    doi = "10.1103/PhysRevD.109.096023",
    journal = "Phys. Rev. D",
    volume = "109",
    number = "9",
    pages = "096023",
    year = "2024"
}

@article{Ravndal:2001ij,
    author = "Ravndal, Finn and Sundberg, Mats",
    title = "{Graviton photon conversion on spin zero and 1/2 particles}",
    eprint = "gr-qc/0112032",
    archivePrefix = "arXiv",
    doi = "10.1142/S0217751X02010881",
    journal = "Int. J. Mod. Phys. A",
    volume = "17",
    pages = "3963--3974",
    year = "2002"
}

@article{CDEX:2026kdd,
    author = "Xu, R. and others",
    collaboration = "CDEX",
    title = "{Search for Cosmic Ray Electron Boosted Dark Matter with the CDEX-10 Experiment}",
    eprint = "2601.08746",
    archivePrefix = "arXiv",
    primaryClass = "hep-ex",
    month = "1",
    year = "2026"
}

@article{Dolgov:2011cq,
    author = "Dolgov, Alexander D. and Ejlli, Damian",
    title = "{Relic gravitational waves from light primordial black holes}",
    eprint = "1105.2303",
    archivePrefix = "arXiv",
    primaryClass = "astro-ph.CO",
    doi = "10.1103/PhysRevD.84.024028",
    journal = "Phys. Rev. D",
    volume = "84",
    pages = "024028",
    year = "2011"
}

@article{Weinberg:1965rz,
    author = "Weinberg, Steven",
    title = "{Photons and gravitons in perturbation theory: Derivation of Maxwell's and Einstein's equations}",
    doi = "10.1103/PhysRev.138.B988",
    journal = "Phys. Rev.",
    volume = "138",
    pages = "B988--B1002",
    year = "1965"
}

@article{Detweiler:1979wn,
    author = "Detweiler, Steven L.",
    title = "{Pulsar timing measurements and the search for gravitational waves}",
    doi = "10.1086/157593",
    journal = "Astrophys. J.",
    volume = "234",
    pages = "1100--1104",
    year = "1979"
}

@article{Hellings:1983fr,
    author = "Hellings, R. w. and Downs, G. s.",
    title = "{UPPER LIMITS ON THE ISOTROPIC GRAVITATIONAL RADIATION BACKGROUND FROM PULSAR TIMING ANALYSIS}",
    doi = "10.1086/183954",
    journal = "Astrophys. J. Lett.",
    volume = "265",
    pages = "L39--L42",
    year = "1983"
}

@article{Rakhmanov:2008is,
    author = "Rakhmanov, M. and Romano, J. D. and Whelan, J. T.",
    editor = "Hughes, S. and Katsavounidis, E.",
    title = "{High-frequency corrections to the detector response and their effect on searches for gravitational waves}",
    eprint = "0808.3805",
    archivePrefix = "arXiv",
    primaryClass = "gr-qc",
    doi = "10.1088/0264-9381/25/18/184017",
    journal = "Class. Quant. Grav.",
    volume = "25",
    pages = "184017",
    year = "2008"
}

@article{Zeldovich1974,
  author = {Zel'dovich, Ya. B.},
  title = {Electromagnetic and gravitational waves in a stationary magnetic field},
  journal = {Sov. Phys. JETP},
  volume = {38},
  pages = {652},
  year = {1974},
  url = {https://www.jetp.ras.ru/cgi-bin/dn/e_038_04_0652.pdf}
}

@article{Raffelt:1987im,
    author = "Raffelt, Georg and Stodolsky, Leo",
    title = "{Mixing of the Photon with Low Mass Particles}",
    reportNumber = "MPI-PAE/PTh-54/87",
    doi = "10.1103/PhysRevD.37.1237",
    journal = "Phys. Rev. D",
    volume = "37",
    pages = "1237",
    year = "1988"
}

@article{Domcke:2022rgu,
    author = "Domcke, Valerie and Garcia-Cely, Camilo and Rodd, Nicholas L.",
    title = "{Novel Search for High-Frequency Gravitational Waves with Low-Mass Axion Haloscopes}",
    eprint = "2202.00695",
    archivePrefix = "arXiv",
    primaryClass = "hep-ph",
    reportNumber = "DESY-22-017, CERN-TH-2022-010",
    doi = "10.1103/PhysRevLett.129.041101",
    journal = "Phys. Rev. Lett.",
    volume = "129",
    number = "4",
    pages = "041101",
    year = "2022"
}

@article{Pappas:2025zld,
    author = {Pappas, Kaliro{\"e} M. W. and others},
    title = "{High-Frequency Gravitational Wave Search with ABRACADABRA-10 cm}",
    eprint = "2505.02821",
    archivePrefix = "arXiv",
    primaryClass = "hep-ex",
    reportNumber = "FERMILAB-CONF-25-0305-T",
    month = "5",
    year = "2025"
}

@article{Liu:2023mll,
    author = "Liu, Tao and Ren, Jing and Zhang, Chen",
    title = "{Limits on High-Frequency Gravitational Waves in Planetary Magnetospheres}",
    eprint = "2305.01832",
    archivePrefix = "arXiv",
    primaryClass = "hep-ph",
    doi = "10.1103/PhysRevLett.132.131402",
    journal = "Phys. Rev. Lett.",
    volume = "132",
    number = "13",
    pages = "131402",
    year = "2024"
}

@article{Ito:2023nkq,
    author = "Ito, Asuka and Kohri, Kazunori and Nakayama, Kazunori",
    title = "{Gravitational Wave Search through Electromagnetic Telescopes}",
    eprint = "2309.14765",
    archivePrefix = "arXiv",
    primaryClass = "gr-qc",
    reportNumber = "KEK-QUP-2023-0018, KEK-TH-2558, KEK-Cosmo-0327, TU-1205",
    doi = "10.1093/ptep/ptae004",
    journal = "PTEP",
    volume = "2024",
    number = "2",
    pages = "023E03",
    year = "2024"
}

@article{Lella:2024dus,
    author = "Lella, Alessandro and Calore, Francesca and Carenza, Pierluca and Mirizzi, Alessandro",
    title = "{Constraining gravitational-wave backgrounds from conversions into photons in the Galactic magnetic field}",
    eprint = "2406.17853",
    archivePrefix = "arXiv",
    primaryClass = "hep-ph",
    reportNumber = "LAPTH-036/24, BARI-TH/761-24",
    doi = "10.1103/PhysRevD.110.083042",
    journal = "Phys. Rev. D",
    volume = "110",
    number = "8",
    pages = "083042",
    year = "2024"
}

@article{Lecce:2026cqo,
    author = "Lecce, Francesca and Cand{\`o}n, Francisco R. and Lella, Alessandro and Mirizzi, Alessandro and Vogel, Julia K. and Zanzarella, Tiziano",
    title = "{Galaxy clusters as cosmic lenses for high frequency gravitational-waves}",
    eprint = "2611.13105",
    archivePrefix = "arXiv",
    primaryClass = "hep-ph",
    month = "11",
    year = "2026"
}

@article{Dolgov:2012be,
    author = "Dolgov, Alexander D. and Ejlli, Damian",
    title = "{Conversion of relic gravitational waves into photons in cosmological magnetic fields}",
    eprint = "1211.0500",
    archivePrefix = "arXiv",
    primaryClass = "gr-qc",
    doi = "10.1088/1475-7516/2012/12/003",
    journal = "JCAP",
    volume = "12",
    pages = "003",
    year = "2012"
}

@article{Dolgov:2013pwa,
    author = "Dolgov, Alexander D. and Ejlli, Damian",
    title = "{Resonant high energy graviton to photon conversion at the post-recombination epoch}",
    eprint = "1303.1556",
    archivePrefix = "arXiv",
    primaryClass = "gr-qc",
    doi = "10.1103/PhysRevD.87.104007",
    journal = "Phys. Rev. D",
    volume = "87",
    number = "10",
    pages = "104007",
    year = "2013"
}

@article{Domcke:2020yzq,
    author = "Domcke, Valerie and Garcia-Cely, Camilo",
    title = "{Potential of radio telescopes as high-frequency gravitational wave detectors}",
    eprint = "2006.01161",
    archivePrefix = "arXiv",
    primaryClass = "astro-ph.CO",
    reportNumber = "DESY-20-097, CERN-TH-2020-082",
    doi = "10.1103/PhysRevLett.126.021104",
    journal = "Phys. Rev. Lett.",
    volume = "126",
    number = "2",
    pages = "021104",
    year = "2021"
}

@article{Weber:1960zz,
    author = "Weber, J.",
    title = "{Detection and Generation of Gravitational Waves}",
    doi = "10.1103/PhysRev.117.306",
    journal = "Phys. Rev.",
    volume = "117",
    pages = "306--313",
    year = "1960"
}

@article{Nieves:1998sg,
    author = "Nieves, Jose F. and Pal, Palash B.",
    title = "{Photogravitational processes}",
    eprint = "hep-ph/9812268",
    archivePrefix = "arXiv",
    reportNumber = "SINP-TNP-98-34",
    month = "12",
    year = "1998"
}

@article{Ito:2023fcr,
    author = "Ito, Asuka and Kohri, Kazunori and Nakayama, Kazunori",
    title = "{Probing high frequency gravitational waves with pulsars}",
    eprint = "2305.13984",
    archivePrefix = "arXiv",
    primaryClass = "gr-qc",
    reportNumber = "KEK-QUP-2023-0011, KEK-TH-2529, KEK-Cosmo-0314, TU-1192",
    doi = "10.1103/PhysRevD.109.063026",
    journal = "Phys. Rev. D",
    volume = "109",
    number = "6",
    pages = "063026",
    year = "2024"
}

@article{McDonald:2024nxj,
    author = "McDonald, Jamie I. and Ellis, Sebastian A. R.",
    title = "{Resonant conversion of gravitational waves in neutron star magnetospheres}",
    eprint = "2406.18634",
    archivePrefix = "arXiv",
    primaryClass = "hep-ph",
    doi = "10.1103/PhysRevD.110.103003",
    journal = "Phys. Rev. D",
    volume = "110",
    number = "10",
    pages = "103003",
    year = "2024"
}

@article{Berlin:2023grv,
    author = {Berlin, Asher and Blas, Diego and Tito D'Agnolo, Raffaele and Ellis, Sebastian A. R. and Harnik, Roni and Kahn, Yonatan and Sch{\"u}tte-Engel, Jan and Wentzel, Michael},
    title = "{Electromagnetic cavities as mechanical bars for gravitational waves}",
    eprint = "2303.01518",
    archivePrefix = "arXiv",
    primaryClass = "hep-ph",
    reportNumber = "FERMILAB-PUB-22-892-SQMS-T",
    doi = "10.1103/PhysRevD.108.084058",
    journal = "Phys. Rev. D",
    volume = "108",
    number = "8",
    pages = "084058",
    year = "2023"
}

@article{Gue:2026kga,
    author = "Gu{\'e}, Jordan and Krokotsch, Tom and Moortgat-Pick, Gudrid",
    title = "{Covariant eigenmode overlap formalism for gravitational wave signals in electromagnetic cavities}",
    eprint = "2602.08507",
    archivePrefix = "arXiv",
    primaryClass = "gr-qc",
    reportNumber = "DESY-26-017",
    doi = "10.1088/1475-7516/2026/08/058",
    journal = "JCAP",
    volume = "08",
    pages = "058",
    year = "2026"
}

@article{Baker:1983tu,
    author = "Baker, Steve and Cousins, Robert D.",
    title = "{Clarification of the Use of Chi Square and Likelihood Functions in Fits to Histograms}",
    reportNumber = "UCLA-HEP-83-3",
    doi = "10.1016/0167-5087(84)90016-4",
    journal = "Nucl. Instrum. Meth.",
    volume = "221",
    pages = "437--442",
    year = "1984"
}

@article{KamLAND:2022ptk,
    author = "Abe, S. and others",
    collaboration = "KamLAND",
    title = "{First measurement of the strange axial coupling constant using neutral-current quasielastic interactions of atmospheric neutrinos at KamLAND}",
    eprint = "2211.13911",
    archivePrefix = "arXiv",
    primaryClass = "hep-ex",
    doi = "10.1103/PhysRevD.107.072006",
    journal = "Phys. Rev. D",
    volume = "107",
    number = "7",
    pages = "072006",
    year = "2023"
}

@article{Gong:2025ves,
    author = "Gong, Yuanlin and Lin, Feiran and Liu, Ning and Su, Liangliang and Wu, Lei",
    title = "{Detecting light dark matter with prompt-delayed events in neutrino experiments}",
    eprint = "2504.13007",
    archivePrefix = "arXiv",
    primaryClass = "hep-ph",
    reportNumber = "CPTNP-2025-005",
    doi = "10.1088/1475-7516/2026/09/014",
    journal = "JCAP",
    volume = "09",
    pages = "014",
    year = "2026"
}

@article{Gao:2020wer,
    author = "Gao, Christina and Liu, Jia and Wang, Lian-Tao and Wang, Xiao-Ping and Xue, Wei and Zhong, Yi-Ming",
    title = "{Reexamining the Solar Axion Explanation for the XENON1T Excess}",
    eprint = "2006.14598",
    archivePrefix = "arXiv",
    primaryClass = "hep-ph",
    reportNumber = "EFI-20-13, FERMILAB-PUB-20-388-T",
    doi = "10.1103/PhysRevLett.125.131806",
    journal = "Phys. Rev. Lett.",
    volume = "125",
    number = "13",
    pages = "131806",
    year = "2020"
}

@article{Xu:2023wog,
    author = "Xu, Heng and others",
    title = "{Searching for the Nano-Hertz Stochastic Gravitational Wave Background with the Chinese Pulsar Timing Array Data Release I}",
    eprint = "2306.16216",
    archivePrefix = "arXiv",
    primaryClass = "astro-ph.HE",
    doi = "10.1088/1674-4527/acdfa5",
    journal = "Res. Astron. Astrophys.",
    volume = "23",
    number = "7",
    pages = "075024",
    year = "2023"
}

@article{Reardon:2023gzh,
    author = "Reardon, Daniel J. and others",
    title = "{Search for an Isotropic Gravitational-wave Background with the Parkes Pulsar Timing Array}",
    eprint = "2306.16215",
    archivePrefix = "arXiv",
    primaryClass = "astro-ph.HE",
    doi = "10.3847/2041-8213/acdd02",
    journal = "Astrophys. J. Lett.",
    volume = "951",
    number = "1",
    pages = "L6",
    year = "2023"
}

@article{Miles:2024seg,
    author = "Miles, Matthew T. and others",
    title = "{The MeerKAT Pulsar Timing Array: the first search for gravitational waves with the MeerKAT radio telescope}",
    eprint = "2412.01153",
    archivePrefix = "arXiv",
    primaryClass = "astro-ph.HE",
    doi = "10.1093/mnras/stae2571",
    journal = "Mon. Not. Roy. Astron. Soc.",
    volume = "536",
    number = "2",
    pages = "1489--1500",
    year = "2024"
}

@article{Liebling:2012fv,
    author = "Liebling, Steven L. and Palenzuela, Carlos",
    title = "{Dynamical boson stars}",
    eprint = "1202.5809",
    archivePrefix = "arXiv",
    primaryClass = "gr-qc",
    doi = "10.1007/s41114-023-00043-4",
    journal = "Living Rev. Rel.",
    volume = "26",
    number = "1",
    pages = "1",
    year = "2023"
}

@article{Cardoso:2019rvt,
    author = "Cardoso, Vitor and Pani, Paolo",
    title = "{Testing the nature of dark compact objects: a status report}",
    eprint = "1904.05363",
    archivePrefix = "arXiv",
    primaryClass = "gr-qc",
    doi = "10.1007/s41114-019-0020-4",
    journal = "Living Rev. Rel.",
    volume = "22",
    number = "1",
    pages = "4",
    year = "2019"
}

@article{Palenzuela:2017kcg,
    author = "Palenzuela, Carlos and Pani, Paolo and Bezares, Miguel and Cardoso, Vitor and Lehner, Luis and Liebling, Steven",
    title = "{Gravitational Wave Signatures of Highly Compact Boson Star Binaries}",
    eprint = "1710.09432",
    archivePrefix = "arXiv",
    primaryClass = "gr-qc",
    doi = "10.1103/PhysRevD.96.104058",
    journal = "Phys. Rev. D",
    volume = "96",
    number = "10",
    pages = "104058",
    year = "2017"
}

@article{Giudice:2016zpa,
    author = "Giudice, Gian F. and McCullough, Matthew and Urbano, Alfredo",
    title = "{Hunting for Dark Particles with Gravitational Waves}",
    eprint = "1605.01209",
    archivePrefix = "arXiv",
    primaryClass = "hep-ph",
    reportNumber = "CERN-TH-2016-106",
    doi = "10.1088/1475-7516/2016/10/001",
    journal = "JCAP",
    volume = "10",
    pages = "001",
    year = "2016"
}

@article{Banks:2023eym,
    author = "Banks, Hannah and Grabowska, Dorota M. and McCullough, Matthew",
    title = "{Gravitational wave backgrounds from colliding exotic compact objects}",
    eprint = "2302.07887",
    archivePrefix = "arXiv",
    primaryClass = "gr-qc",
    reportNumber = "CERN-TH-2023-016, IQuS@UW-21-044",
    doi = "10.1103/PhysRevD.108.035017",
    journal = "Phys. Rev. D",
    volume = "108",
    number = "3",
    pages = "035017",
    year = "2023"
}

@article{Wang:2019kaf,
    author = "Wang, Sai and Terada, Takahiro and Kohri, Kazunori",
    title = "{Prospective constraints on the primordial black hole abundance from the stochastic gravitational-wave backgrounds produced by coalescing events and curvature perturbations}",
    eprint = "1903.05924",
    archivePrefix = "arXiv",
    primaryClass = "astro-ph.CO",
    reportNumber = "KEK-Cosmo-234, KEK-TH-2113",
    doi = "10.1103/PhysRevD.99.103531",
    journal = "Phys. Rev. D",
    volume = "99",
    number = "10",
    pages = "103531",
    year = "2019",
    note = "[Erratum: Phys.Rev.D 101, 069901 (2020)]"
}

@article{Dong:2015yjs,
    author = "Dong, Ruifeng and Kinney, William H and Stojkovic, Dejan",
    title = "{Gravitational wave production by Hawking radiation from rotating primordial black holes}",
    eprint = "1511.05642",
    archivePrefix = "arXiv",
    primaryClass = "astro-ph.CO",
    doi = "10.1088/1475-7516/2016/10/034",
    journal = "JCAP",
    volume = "10",
    pages = "034",
    year = "2016"
}

@article{Hasegawa:2019amx,
    author = "Hasegawa, Taiki and Okada, Nobuchika and Seto, Osamu",
    title = "{Gravitational waves from the minimal gauged $U(1)_{B-L}$ model}",
    eprint = "1904.03020",
    archivePrefix = "arXiv",
    primaryClass = "hep-ph",
    reportNumber = "EPHOU-19-004",
    doi = "10.1103/PhysRevD.99.095039",
    journal = "Phys. Rev. D",
    volume = "99",
    number = "9",
    pages = "095039",
    year = "2019"
}

@article{Croon:2024mde,
    author = "Croon, Djuna Lize and Weir, David James",
    title = "{Gravitational waves from phase transitions}",
    eprint = "2410.21509",
    archivePrefix = "arXiv",
    primaryClass = "hep-ph",
    reportNumber = "HIP-2024-23/TH",
    doi = "10.1080/00107514.2024.2423496",
    journal = "Contemp. Phys.",
    volume = "65",
    number = "2",
    pages = "75--96",
    year = "2024"
}

@article{Kamionkowski:1993fg,
    author = "Kamionkowski, Marc and Kosowsky, Arthur and Turner, Michael S.",
    title = "{Gravitational radiation from first order phase transitions}",
    eprint = "astro-ph/9310044",
    archivePrefix = "arXiv",
    reportNumber = "IASSNS-HEP-93-44, FERMILAB-PUB-93-235-A",
    doi = "10.1103/PhysRevD.49.2837",
    journal = "Phys. Rev. D",
    volume = "49",
    pages = "2837--2851",
    year = "1994"
}

@article{Hindmarsh:2013xza,
    author = "Hindmarsh, Mark and Huber, Stephan J. and Rummukainen, Kari and Weir, David J.",
    title = "{Gravitational waves from the sound of a first order phase transition}",
    eprint = "1304.2433",
    archivePrefix = "arXiv",
    primaryClass = "hep-ph",
    reportNumber = "HIP-2013-07-TH",
    doi = "10.1103/PhysRevLett.112.041301",
    journal = "Phys. Rev. Lett.",
    volume = "112",
    pages = "041301",
    year = "2014"
}

@article{Ai:2025fqw,
    author = "Ai, Wen-Yuan",
    title = "{High-frequency gravitational waves from a first-order phase transitions}",
    eprint = "2508.02794",
    archivePrefix = "arXiv",
    primaryClass = "hep-ph",
    doi = "10.1103/4v2z-fqsx",
    journal = "Phys. Rev. D",
    volume = "113",
    number = "5",
    pages = "056007",
    year = "2026"
}

@article{Easther:2006vd,
    author = "Easther, Richard and Giblin, Jr., John T. and Lim, Eugene A.",
    title = "{Gravitational Wave Production At The End Of Inflation}",
    eprint = "astro-ph/0612294",
    archivePrefix = "arXiv",
    doi = "10.1103/PhysRevLett.99.221301",
    journal = "Phys. Rev. Lett.",
    volume = "99",
    pages = "221301",
    year = "2007"
}

@article{Dufaux:2007pt,
    author = "Dufaux, Jean Francois and Bergman, Amanda and Felder, Gary N. and Kofman, Lev and Uzan, Jean-Philippe",
    title = "{Theory and Numerics of Gravitational Waves from Preheating after Inflation}",
    eprint = "0707.0875",
    archivePrefix = "arXiv",
    primaryClass = "astro-ph",
    doi = "10.1103/PhysRevD.76.123517",
    journal = "Phys. Rev. D",
    volume = "76",
    pages = "123517",
    year = "2007"
}

@article{Lozanov:2019ylm,
    author = "Lozanov, Kaloian D. and Amin, Mustafa A.",
    title = "{Gravitational perturbations from oscillons and transients after inflation}",
    eprint = "1902.06736",
    archivePrefix = "arXiv",
    primaryClass = "astro-ph.CO",
    doi = "10.1103/PhysRevD.99.123504",
    journal = "Phys. Rev. D",
    volume = "99",
    number = "12",
    pages = "123504",
    year = "2019"
}

@article{Servant:2023tua,
    author = "Servant, G{\'e}raldine and Simakachorn, Peera",
    title = "{Ultrahigh frequency primordial gravitational waves beyond the kHz: The case of cosmic strings}",
    eprint = "2312.09281",
    archivePrefix = "arXiv",
    primaryClass = "hep-ph",
    reportNumber = "DESY-23-202, CERN-TH-2023-226",
    doi = "10.1103/PhysRevD.109.103538",
    journal = "Phys. Rev. D",
    volume = "109",
    number = "10",
    pages = "103538",
    year = "2024"
}

\end{document}